\documentclass[
  journal=jacsat,
  manuscript=article,
  doi=true, 
]{achemso}

\SectionNumbersOn

\usepackage[utf8]{inputenc}
\usepackage[T1]{fontenc}
\usepackage{microtype}
\usepackage{csquotes}
\usepackage{multirow}
\usepackage{caption}

\usepackage[version=4]{mhchem}

\usepackage{amsmath}
\usepackage{amssymb}
\usepackage{bm}

\usepackage{graphicx}
\usepackage{subcaption}
\usepackage{booktabs}
\usepackage{diagbox}
\usepackage{float}

\usepackage{xcolor}
\usepackage{url}

\usepackage[symbol]{footmisc}

\DeclareMathOperator{\arcsinh}{arcsinh}

\title{A New Analytic Interpolation Ansatz for the Homogeneous Electron Gas and its Consequences for Non-Empirical Density Functionals}

\author{Andreas Riedmiller}
\affiliation{Organisch-Chemisches Institut\\
and Center for Multiscale Theory and Computation,\\
University of M\"unster,\\
Corrensstra{\ss}e 36, 48149 M\"unster, Germany}

\author{Johannes Neugebauer}
\affiliation{Organisch-Chemisches Institut\\
and Center for Multiscale Theory and Computation,\\
University of M\"unster,\\
Corrensstra{\ss}e 36, 48149 M\"unster, Germany}
\email{j.neugebauer@uni-muenster.de}

\begin{document}

\vfill
\date{\today}

\newpage

%\begin{abstract}
\section*{Abstract}

A novel analytical interpolation ansatz for the correlation energy density of the homogenous electron gas is generated by the application of symbolic regression. A subsequent asymptotic refinement to the known high and low density limits results in highly accurate model expressions. Comparisons to currently used parametrizations for three different Quantum Monte Carlo data sets, extrapolated to the thermodynamic limit of the homogenous electron gas, demonstrate the accuracy of the model expressions, which is comparable with or higher than that of existing models. The effect of variations in the HEG parametrization, due to differences in the analytic expression and optimization coefficients, are investigated for self-consistent-field solutions and linear-response properties. Results indicate that energy differences are not considerably affected by changing the HEG parametrization. However, numerical anomalies of linear-response excitation energies of the order of 0.1~eV are found for all classes of non-empirical functionals. Those anomalies seem to be correlated to the first-order variation of the correlation energy functional with respect to the correlation energy parametrization of the homogenous electron gas. This study demonstrates the applicability of symbolic regression for the generation of correlation-energy-density parametrizations with unprecedented accuracy and the effect of increased precision for electronic structure calculations.   

%\end{abstract}

\section{Introduction}

Density functional theory in the Kohn--Sham framework~\cite{HK_Paper,KS_Paper} relies on the mapping of the interacting electron density onto a non-interacting, Fermionic reference system via the construction of a multiplicative potential that effectively includes the missing exchange-correlation contributions, in addition to the electrostatic interactions. Practical simulations of realistic electronic structures depend on the accuracy of the underlying approximations~\cite{LJHG2025,GHBENGrimme2017,BGrimme2022} to the analytically unknown closed form of the exact exchange-correlation (XC) energy functional and hence its potential~\cite{Kraisler2020,KZV2023} for the construction of a reasonable Kohn--Sham system.\\

Non-empirical approximations can be constructed by constraining analytical expressions for the energy density per particle to suffice a subset of the known exact conditions of the universal exchange--correlation energy functional~\cite{KLP2023}. An increased number of exact conditions can be matched by the addition of semi- or non-local density dependencies, e.g. the gradient of the electron density~\cite{PBE} or the kinetic energy density~\cite{r2scan}, in the functional form. Such systematic extensions~\cite{PK2001} to the local-density-approximation (LDA) are given by the generalized-gradient-approximation (GGA), the meta-generalized-gradient-approximation (MGGA) and their long-range corrected (LC) versions.\\

A common constraint for all functional classes is the uniformity condition~\cite{KLP2023}. It states that the exchange-correlation energy density of the analytical model should be identical to the energy density of the homogeneous electron gas (HEG) in the limit of a vanishing electron density gradient. For this reason, most of the currently used non-empirical functionals explicitly use a parametrization of the HEG-XC-energy-density in the construction of their models. These parametrizations can be fitted to recover many-body or quantum-Monte-Carlo reference data, or they can be non-empirically constructed by the interpolation of the known high- and low-density asymptotics. A comprehensive summary and discussion of various HEG parametrizations can be found in Ref.~\citenum{tran2026semi}.\\

The most commonly applied parametrisations PW92~\cite{PW92} and VWN5~\cite{VWN} are based on an analytical model for the un-/polarized correlation energy density per particle fitted to the QMC data of Ceperly and Alders, combined with a spin-interpolation, based on a fit for the spin-stiffness data from RPA calculations~\cite{CA1980}. QMC studies, summarized in the review of Loos and Gill~\cite{Loos2016}, cover a wider range of spin-polarized correlation energy densities that are not yet fully parametrized. Here, we are going to use symbolic regression, following upon our previous work in Ref.~\citenum{RN2025} for a simple and highly accurate interpolation guess. Subsequently, we refine various model expressions to include the asymptotics in first order of the high- and low density limit. With these models, which yield unprecedented numerical prescision for the HEG correlation energy density, we study the deviations in energies and response properties induced by different HEG parametrizations within non-empirical LDA, GGA and MGGA frameworks. We address both errors induced by non-perfect numerical fits and differences due to variations in the underlying reference data.\\ 

This work is organized follows: In Section 2, we first introduce the parametrization models obtained from symbolic regression and the asymptotic refinement, before we describe the model-specific optimization procedure of the spin interpolation and its precision for three distinct QMC data sets. We then present a summary of the technical details for the algebraic implementation of the parametrizations and their numerical evaluation on molecular grids. Subsequently, numerical results for selected molecular systems for the functional classes (LC-)LDA, (LC-)GGA and MGGA are presented. Local electron- and energy-density deviations induced by the application of different correlation-energy density parametrizations are correlated with global energy differences and linear-response excitation energies. Finally, we discus the found anomalies in the excitation energies and their relation to differences in the correlation potential and kernel, before we conclude from our results in Section 5. 

\section{Methodology}
\subsection{Interpolation Ansatz}

The procedure for the construction of our parametrization, as a function of the Wigner--Seitz radius $r_{\rm{s}}=\left(\frac{3}{4\pi\rho}\right)^{\frac{1}{3}}$ with the electron density $\rho(\mathbf{r})=\rho_{\alpha}(\mathbf{r})+\rho_{\beta}(\mathbf{r})$ and the spin-polarization $\zeta=\frac{\rho_{\alpha}-\rho_{\beta}}{\rho}$, consists of two parts. Firstly, we applied the symbolic regression software PySR~\cite{C2023} to an extended, spin-unpolarized QMC data set as described in detail in our previous work Ref~\citenum{RN2025}. The evolution of analytic models balances accuracy with simplicity and results in models with the correct limits for high and low densities. Secondly, we adjusted the asymptotic behavior of our best model expression for the HEG correlation energy density in order to recover the leading order asymptotics of the high density limit~\cite{Loos2016} (HDL), given by
\begin{equation}
    \epsilon_{\rm{C}}^{\rm{HDL}}(r_s,\zeta) = a_0(\zeta)\ln{r_s}+b_0(\zeta).
\end{equation}
The spin-polarization dependence of the coefficients are accurately fitted by the following polynomial expressions~\cite{SPS2010,BP2018} 
\begin{equation}
    a_0(\zeta) = (-35.57\cdot\zeta^8+50.44\cdot\zeta^6-24.76\cdot\zeta^4-5.66\cdot\zeta^2+31.09)\cdot10^{-3}
\end{equation}
\begin{equation}
    b_0(\zeta) = (-21.36\cdot\zeta^8+36.43\cdot\zeta^6-13.58\cdot\zeta^4+19.69\cdot\zeta^2-46.92)\cdot10^{-3}.
\end{equation}
The leading order of the low density limit~\cite{Loos2016} (LDL) is given by 
\begin{equation}
    \epsilon_{\rm{C}}^{\rm{LDL}}(r_s,\zeta) = \frac{f_0-c_x(\zeta)}{r_s}
    \label{HDL}
\end{equation}
with the spin-scaling function 
\begin{equation}
    c_x(\zeta) = -\frac{3}{4\pi}\left(\frac{9\pi}{4}\right)^{\frac{1}{3}}\left(\frac{(1+\zeta)^{\frac{4}{3}}+(1-\zeta)^{\frac{4}{3}}}{2}\right)
    \label{LDL}
\end{equation}
of the exchange energy density per particle and the Madelung constant (in Hartree) of the bcc Wigner crystal~\cite{Fuchs1935} $f_0=-0.895930$. \\

The symbolic regression was performed on the spin-unpolarized QMC data collected in Ref.~\citenum{Loos2016}, extended by weighted data points for the HDL and LDL, according to Ref.~\citenum{RN2025}. The best candidate expression from that work can be used as a novel parametrization of the form
\begin{equation}
    \epsilon_{\rm{C}}^{\rm{SRmodel}}(r_s) = -c_1\ln{\left(1+\frac{c_2\cdot\arcsinh{r_s}+c_3}{r_s}\right)}
    \label{SymbolicRegression}
\end{equation}
with only three fitting parameters and the correct analytic limits. The asymptotic behavior of the model expression in the high density regime (see Appendix)
\begin{equation}
    \epsilon_{\rm{C}}^{\rm{SRmodel}}(r_s) \sim -c_1\ln{c_3} +c_1\ln{r_s} \quad \text{as} \quad r_s \to 0
    \label{Symbolic_Regression_HDL}
\end{equation}
can be matched to the leading order in the HDL by setting the parameters $c_1=a_0(\zeta=0)$ and $c_2=e^{-b_0(\zeta=0)/a_0(\zeta=0)}$, thereby reducing the number of free parameters to one. The asymptotic behavior in the low density regime (with a detailed derivation in the SI)
\begin{equation}
        \epsilon_{\rm{C}}^{\rm{SRmodel}}(r_s) \sim -c_1c_2\frac{\ln{(r_s)}}{r_s}-c_1\frac{c_2\ln{(2)}+c_3}{r_s} \quad \text{as} \quad r_s \to \infty
        \label{Sympbolic_Regression_LDL}
\end{equation}
is not directly adjustable to the LDL, since the leading term is proportional to $\ln(r_s)/r_s$. Hence, we extended our model expression from Eq.~(\ref{SymbolicRegression}) to a new model, 
\begin{equation}
    \epsilon_{\rm{C}}^{\rm{Mod1}}(r_s,\zeta) = -c_1(\zeta)\ln{\left(1+\frac{c_2(\zeta)(\arcsinh{(b(\zeta)r_s)}-\ln(2)-e^{\frac{-b(\zeta)}{r_s}}\ln(b(\zeta)r_s))+c_3(\zeta)}{r_s}\right)},
    \label{model1}
\end{equation}
in order to overcome the limitations of the symbolic regression with the addition of two correction terms together with a range-separation parameter, as a function of the spin-polarization $b(\zeta)=2.2\cdot10^{-4}\cdot((1-\zeta^4)^\frac{1}{4}+1.0)$.
The high density asymptotic 
\begin{equation}
    \epsilon_{\rm{C}}^{\rm{Mod1}}(r_s,\zeta) \sim -c_1(\zeta)\ln{(c_3(\zeta)-c_2(\zeta)\ln(2))}+c_1(\zeta)\ln(r_s) \quad \text{as} \quad r_s \to 0
\end{equation}
can be matched with the leading order HDL, if 
\begin{equation}
    c_1^{\rm{HDL}}(\zeta) = a_0(\zeta)
    \label{Constrain1}
\end{equation}
and 
\begin{equation}
    c_2^{\rm{HDL}}(\zeta) = \frac{1}{\ln(2)}\left(c_3(\zeta)-e^{-b_0(\zeta)/a_0(\zeta)}\right).
    \label{HDL_param}
\end{equation}
The corrected low density asymptotic 
\begin{equation}
        \epsilon_{\rm{C}}^{\rm{Mod1}}(r_s,\zeta) \sim -c_1(\zeta)\frac{c_3(\zeta)}{r_s} \quad \text{as} \quad r_s \to \infty
\end{equation}
can be matched with the leading order LDL, if 
\begin{equation}
    c_3(\zeta)=\frac{c_x(\zeta)-f_0}{a_0(\zeta)}.
    \label{Constrain2}
\end{equation}
All three constrains Eqs.~(\ref{Constrain1},\ref{HDL_param},\ref{Constrain2}) together would uniquely determine the set of parameters $\{c_1(\zeta),c_2(\zeta),c_3(\zeta)\}$. Therefore, a range-separation ansatz 
\begin{equation}
    c_2(\zeta) = c_2^{\rm{opt}}(\zeta)e^{\frac{-b(\zeta)}{r_s}}+\left(1-e^{\frac{-b(\zeta)}{r_s}}\right)c_2^{\rm{HDL}}(\zeta)
\label{RangeSepc2}
\end{equation}
is introduced, in order to restore one variational degree of freedom. This ansatz allows for a numerical optimization of the newly introduced parameter $c_2^{\rm{opt}}$ on the intermediate density regime with constraints on the HDL and LDL asymptotics. The parameter $c_2^{\rm{opt}}(\zeta)$ is fitted against QMC data, whereas $c_2^{\rm{HDL}}(\zeta)$, given by Eq.~(\ref{HDL_param}), restores the correct leading order of the HDL.\\

The first asymptotically corrected interpolation model in Eq.~(\ref{model1}) can be simply extended by a second variational degree of freedom $c_4(\zeta)$ as follows,
\begin{equation}
    \epsilon_{\rm{C}}^{\rm{Mod2}}(r_s,\zeta) = -c_1(\zeta)\ln{\left(1+\frac{c_2(\zeta)\left(\arcsinh{(b r_s)}-\ln(2)-e^{\frac{-b}{r_s}}\ln(b r_s)\right)+c_3(\zeta)}{r_s}+\frac{c_4(\zeta)}{\sqrt{r_s^{3e^{-b/r_s}}}}\right)}.
\label{model2}
\end{equation}
The additional term does not affect the leading order of the asymptotic series compared to the first model expression, hence the same constraints, Eqs.~(\ref{Constrain1},\ref{HDL_param},\ref{Constrain2}), and the combination with the RS ansatz in Eq.~(\ref{RangeSepc2}) can be applied to restore both HDL and LDL. The variational freedom introduced by the second fitting parameter $c_4(\zeta)$ also allows to choose a constant (spin-polarization independent) range separation parameter, set to be $b=3.3\cdot10^{-4}$. Constraining the range-seperation parameter to a constant value during the optimization of the spin-polarized data prevents the overfitting of the low and high density regime. The currently used value of $b$ was determined by a comparison of pre-optimized values for the para- and ferromagnetic data set and chosen such that both cases can be equally well captured by a single range separation parameter. Since we are not aiming to restore higher orders of the LDL, the association of $c_4(\zeta)$ with the spin-independent harmonic zero-point energy coefficient~\cite{Carr1961} $f_1=1.325$ of the bcc Wigner crystal is not accounted for. Instead, we are using $c_4(\zeta)$ as a free fitting parameter that can be simultaneously optimized with $c_2^{\rm{opt}}(\zeta)$ to enhance the accuracy of the first model expression. \\

\subsection{Optimization of the model parameters}

The correlation energy density per electron is defined as,
\begin{equation}
    \epsilon_{\rm{c}}(r_{\rm{s}},\zeta) = \epsilon^{\rm{reference}}_{\rm{total}}(r_{\rm{s}},\zeta) - \epsilon_{\rm{t}}(r_{\rm{s}},\zeta) - \epsilon_{\rm{x}}(r_{\rm{s}},\zeta), 
\end{equation}
i.e., as the difference between the total electronic energy density $\epsilon_{\rm{total}}$, and the kinetic ($\epsilon_{\rm{t}}$) and exchange ($\epsilon_{\rm{x}}$) energy densities. Spin-symmetry $\epsilon_{\rm{c}}(r_{\rm{s}},\zeta)=\epsilon_{\rm{c}}(r_{\rm{s}},-\zeta)$ have to be enforced for stable unrestricted self-consistent field calculations. The numerical values for the total electronic energy density of the HEG are collected from  Ref.~\citenum{Loos2016}, which reports spin-polarized energy densities from Ref.~\citenum{SND2013} for $2 \leq r_{\rm{s}} \leq 20$, and from Ref.~\citenum{ZLC2002} for the range $40 \leq r_{\rm{s}} \leq 100$. We excluded values with $r_{\rm{s}}<2$ in accordance with the suggestion of Ref.~\citenum{BP2018} that constraint-satisfying parametrizations might be more accurate than the QMC data in this regime. Furthermore, the spin-polarization values from Ref.~\citenum{SND2013} for $2 \leq r_{\rm{s}} \leq 20$ are incorrectly reported in Ref.~\citenum{Loos2016} with $0.333$ and $0.667$ instead of the accurate values $\frac{40}{118}\approx 0.338$ and $\frac{78}{118}\approx 0.661$. The associated splitting of the data set can lead to biased optimizations of the spin-interpolation, due to the over-representation of low-density values for $\zeta=0.333$ and $\zeta=0.666$. \\

The correct determination of the electronic energy of the homogeneous electron gas is still an active field of research~\cite{ADV2023,ADV2023unpol,SND2013,ZLC2002,PNL2014,WHG2023,CSH2023,SBG2012} without a clear consensus on a final benchmark set of energies. Variations in the resulting energies seems to be introduced by different architectures for the  wavefunction ansatz and the fixed-node approximation for finite systems. Those energies are extrapolated towards the thermodynamic limit in order to capture the physics of the uniform state. But recently a study based on an interaction renormalized random-phase approximation~\cite{BAE2024} questioned the validity of the currently applied thermodynamic extrapolation schemes. \\

We restrict our study to QMC data sets that are extrapolated to the thermodynamic limit, and hence do not consider the high precision results for finite systems obtained from quantum-neural-network states~\cite{PNL2014,WHG2023,CSH2023} and QM-FCI~\cite{SBG2012}, or the RPA data given in Ref.~\citenum{BAE2024}. Our goal is to demonstrate that both analytic models are able to parameterize extrapolated QMC data sets with comparable or higher accuracy than the currently used parametrizations. Furthermore, a demonstration of the general usability of our models is demonstrated by the optimization of the para- and ferromagnetic Ceperley and Alder (CA) data set from Ref.~\citenum{CA1980} as well as the more recent data set of Azadi, Drummond and Vinko (ADV)~\cite{ADV2023,ADV2023unpol} in comparison with the aforementioned QMC data from Spink (SC)~\cite{SND2013} and Ceperley~\cite{ZLC2002}. An upper bound to the numerical deviations between the considered QMC data sets can be approximated by $10^{-4}~\rm{a.u.}$, which is thereby the minimum accuracy necessary for the model expressions to integrate the method-depended QMC deviations. The accuracy associated with the discussed boundary does not exclude the possibility that our models are biased towards the errors introduced by the extrapolation schemes for the thermodynamic limit. \\

The optimization of the first model expression in Eq.~(\ref{model1}) proceeds as follows (see SI for the full optimization script): The range-separation parameters for the para- and ferromagnetic case were estimated by a combined pre-optimization of $b$ and $c$ with SciPy~\cite{2020SciPy-NMeth}, based on the Levenberg–Marquardt algorithm~\cite{Levenberg1944,M63}. The functional form of the spin-interpolation of $b(\zeta)$
\begin{equation}
    b(\zeta) = ((b_{\rm{para}}-b_{\rm{ferro}})(1-\zeta^4)^{\frac{1}{4}}+b_{\rm{ferro}})\cdot10^{-4}
\end{equation}
was chosen in order to recover an elliptic spin-interpolation of the remaining parameter $c(\zeta) = c_2^{\rm{opt}}(\zeta)$ from Eq.~(\ref{RangeSepc2}), 
\begin{equation}
    c(\zeta) = (c_{\rm{para}}-c_{\rm{ferro}})\sqrt{1-\zeta^2}+c_{\rm{ferro}},
    \label{EllipticSpinInter}
\end{equation}
without the introduction of additional fitting parameters. Therefore, this simple ansatz depends only on two fitting parameters $c_{\rm{para}}=-1.14913119$ and $c_{\rm{ferro}}=-1.72120695$, obtained from the optimization of the para- and ferromagentic data set. The high- and low-density asymptotics, the analytic limits and the differentiability of this model are tested via the symbolic algebra package Sympy~\cite{Sympy}.\\

\begin{figure}[H]
    \centering
    \includegraphics[width=0.7\textwidth]{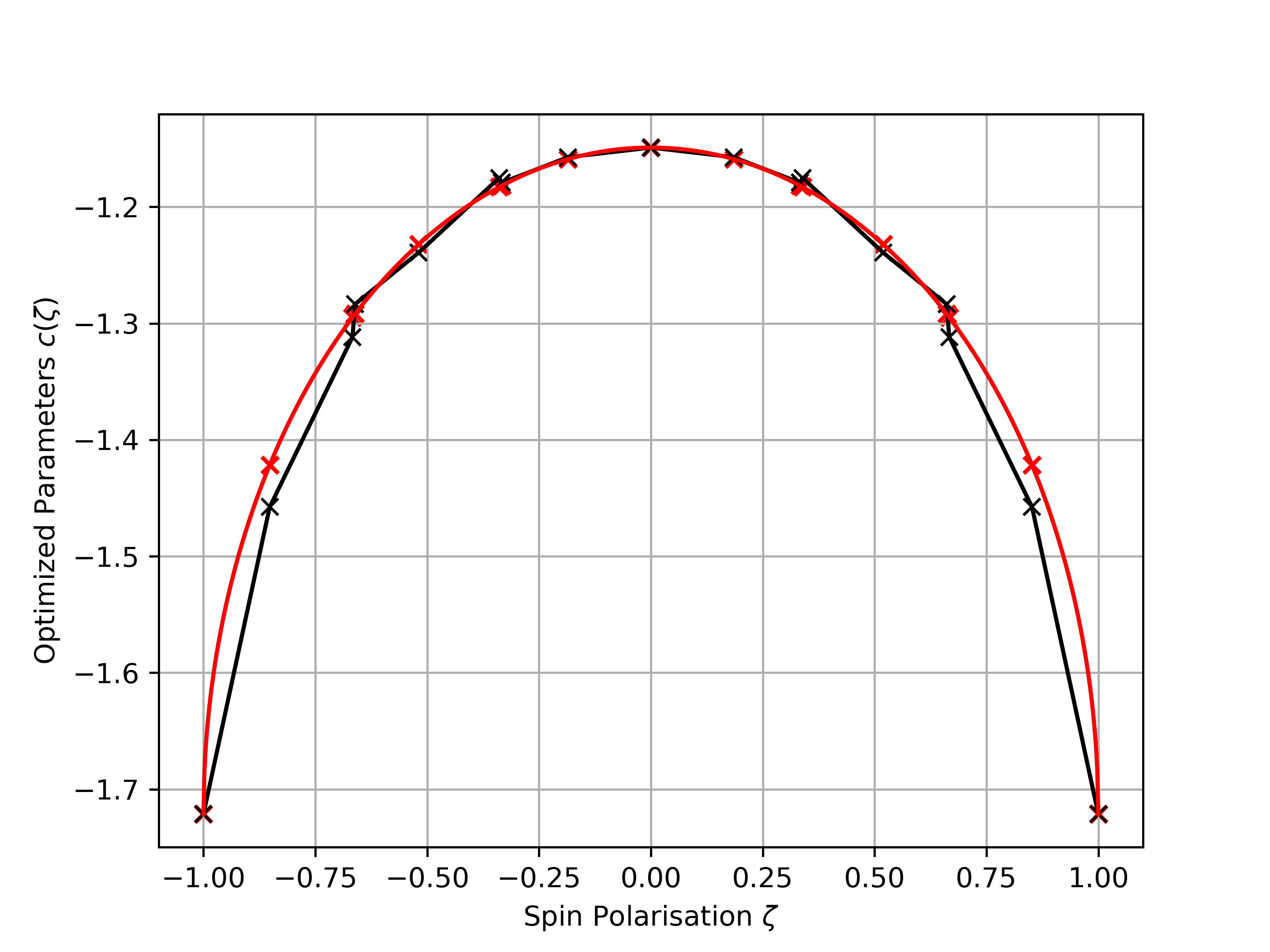} 
    \caption{Optimized fitting parameters $c$ in Eq.~(\ref{model1}) as a function of the spin-polarization [black] and the elliptic spin-interpolation from Eq.~(\ref{EllipticSpinInter}) [red].}
    \label{Model1OptC}
\end{figure}

\begin{table}[H]
\begin{tabular}{lrrr}
\hline
         & SC          & ADV         & CA          \\ \hline
$\rm{c}_{\rm{para}}$  & $-$1.13793942 & $-$1.13748644 & $-$1.14665265 \\
$\rm{c}_{\rm{ferro}}$ & $-$1.72120695 & $-$1.70391879 & $-$1.70107548 \\
\caption{Fitting parameters in atomic units of the para- and ferromagnetic QMC data sets SC~\cite{SND2013,ZLC2002}, ADV~\cite{ADV2023,ADV2023unpol} and CA~\cite{CA1980} for the elliptic spin-interpolation ansatz in Eq.~\ref{EllipticSpinInter}.}
\label{FitParamElliptic}
\end{tabular}
\end{table}

The fitting parameters for spin-polarizations $\zeta=0.333$ and $\zeta=\frac{40}{118}$ as well as $\zeta=0.666$ and $\zeta=\frac{78}{118}$ , as shown in Fig.~\ref{Model1OptC}, do not coincide. This might be caused by the overfitting of high- or low-density values for the respective data set. The elliptic spin-interpolation of $c(\zeta)$, see Tab.~\ref{FitParamElliptic}, exhibits deviations close to the ferromagnetic state.  Nevertheless, the model outperforms the currently used PW92, VWN, as well as the modified Cha16 and the non-empirical Wu20 parametrizations (as implemented according to the LibXC~\cite{LibXC} conventions) on the whole spin-polarized data set with a root mean square error of the order of $10^{-5}~\rm{a.u.}$. Optimization against the para- and ferromagnetic data sets of Ceperly-Alder and Azadi, Drummond and Vinko in Tab.~\ref{RMS_Parametrizations} leads to a total root mean square error of the order $10^{-5}~\rm{a.u.}$, which is comparable to the other parametrizations, and hence demonstrates the general usability of this ansatz.\\

\begin{figure}[H]
    \centering
    \includegraphics[width=\textwidth]{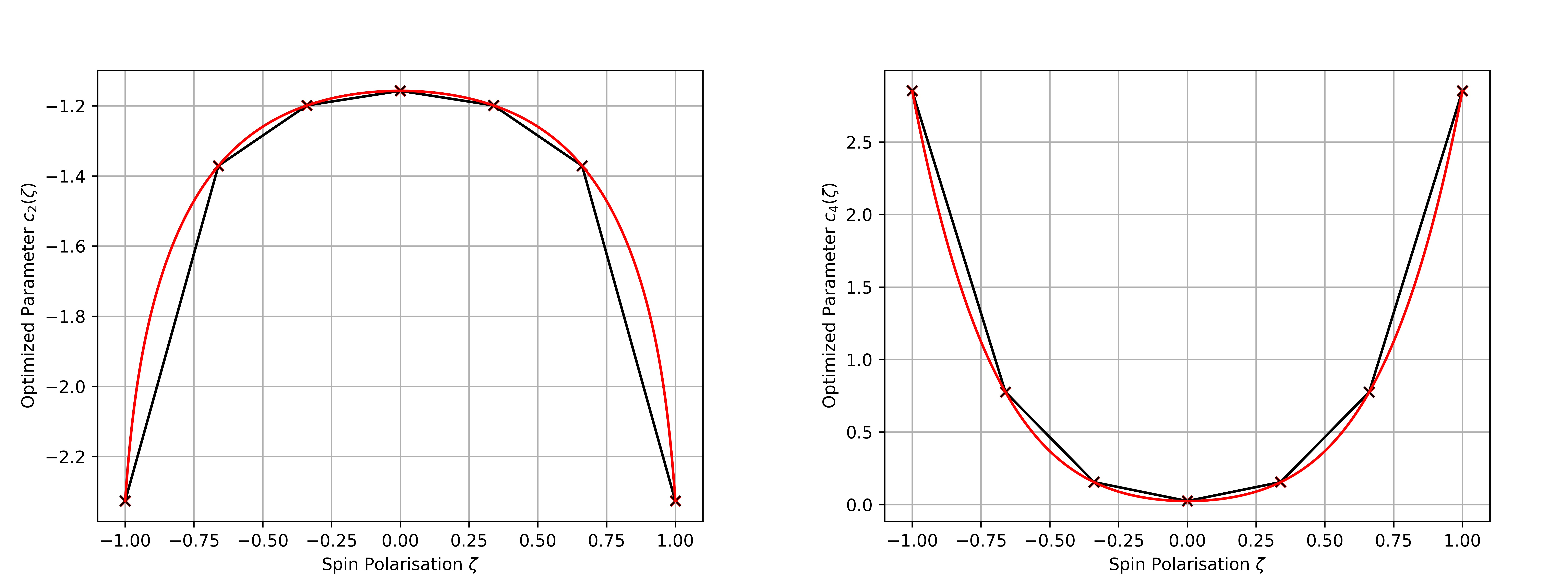}
    \captionsetup{font=small}
    \caption{Spin-interpolation functions, Eq.~(\ref{ExpoAnsatz}),
    [red] for the optimized parameters of the second parametrization
    model, Eq.~(\ref{model2}), [black].}
    \label{Model2Opt}
\end{figure}

The second model expression, Eq.~(\ref{model2}) is designed to maximize the accuracy against the QMC data, by an increased complexity of the analytic expression with two spin-dependent fitting parameters $c_2(\zeta)$ and $c_4(\zeta)$. The introduced degrees of freedom can lead to an over-fitting if the data set is biased towards high- or low-density values. Therefore, we excluded the low-density data available for $\zeta=0.333$ and $\zeta=0.666$ from the training set and used those values only for the determination of the root-mean square error. Both spin interpolations (see Fig.~\ref{Model2Opt}) for $c_2$ and $c_4$  were fitted by a linear combination of symmetric exponential functions with $n,m = 2i, i\in\mathbb{N}$. In the case of 
\begin{equation}
    c_2(\zeta) = -a_1 e^{k_2\zeta^{n}} - a_2 e^{k_2\zeta^{m}} + a_3
\label{ExpoAnsatz}
\end{equation}
the constraints are set by
\begin{align}
a_2 &=
\left(-e^{k_2\zeta_i^m}+e^{k_2\zeta_i^n}\right)^{-1}\left(c_2\left(\frac{40}{118}\right)-\frac{c_2(0)+\bigl(c_2(1)-c_2(0)\bigr)}{-e^{k_2}+1}\left(e^{k_2\zeta_i^n}-1\right)\right), \\
a_1 &= \frac{c_2(1)-c_2(0)}{e^{k_2}+1} - a_2, \\
a_3 &= c_2(0) - a_1 - a_2
\end{align}
in order to preserve the spin-polarization symmetry as well as the accuracy of the optimizations for $\zeta = \{0, \frac{40}{118}, 1.0\}$. Similarly, $c_4(\zeta)$ was fitted by the ansatz 
\begin{equation}
    c_4(\zeta) = a_1 e^{k_4\zeta^{n}} + a_2 e^{k_4\zeta^{m}} + a_3
\end{equation}
with the corresponding constraints
\begin{align}
a_2 &=\left(e^{k_4\zeta_i^m}-e^{k_4\zeta_i^n}\right)^{-1}\left(c_4\left(\frac{78}{118}\right)-\frac{c_4(0)-\left(c_4(1)-c_4(0)\right)}{e^{k_4}-1}\left(e^{k_4\zeta_i^n}-1\right)\right), \\
a_1 &= \frac{c_4(1)-c_4(0)}{e^{k_4}-1} - a_2, \\
a_3 &= c_2(0) - a_1 - a_2.
\end{align}

In both cases only one additional spin-polarized data point is necessary to analytically determine the three constants $a_1,a_2,a_3$ of the spin-interpolation. The remaining two exponential parameters $k_2$ and $k_4$ are optimized via least squares. The specific values of the spin-polarization and the values of the integer exponents were chosen and not fitted. The eight fitting parameters of the spin-polarized parametrization are listed in Tab.~\ref{Model2Params}. The overall accuracy of this model outperforms all other tested parametrizations including our first model, Eq.~(\ref{model1}), on the three QMC data sets (SC, ADV and CA), as can be seen in Tab.~\ref{RMS_Parametrizations}.  \\

\subsection{Validation}

\begin{figure}[H]
    \centering
    \includegraphics[width=0.8\textwidth]{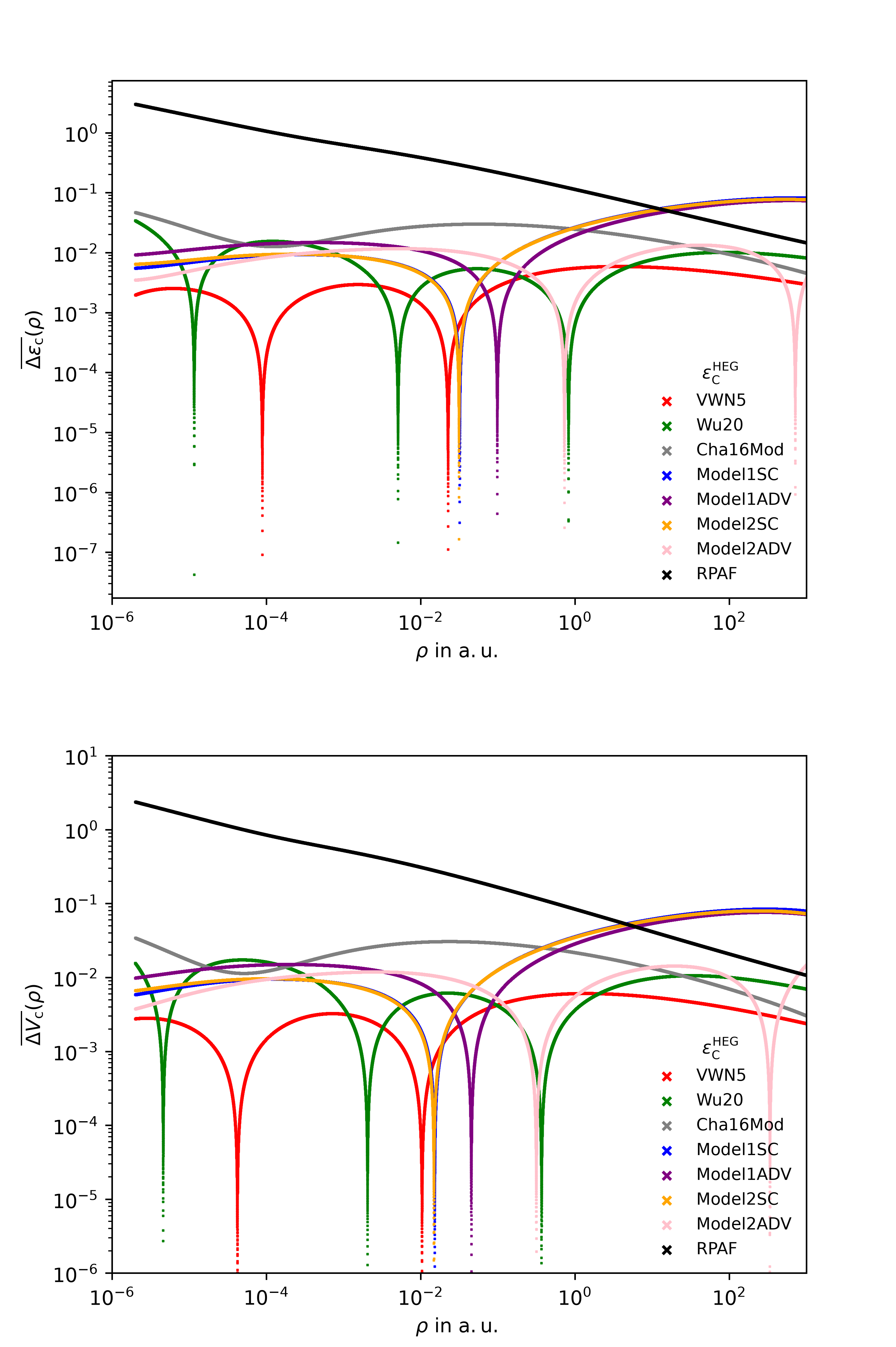}
    \captionsetup{font=small}
    \caption{Top: Absolute deviation of various HEG correlation energy 
    densities $\epsilon_{\rm{C}}^{\rm{HEG}}$ with respect to PW92 as a 
    function of the electron density. Bottom: Relative deviation 
    $\overline{\Delta V_{\rm{C}}}=
    \frac{\left|V_{\rm{C}}^{\rm{PW92}}-
    V_{\rm{C}}^{\rm{Parametrization}}\right|}
    {\left|V_{\rm{C}}^{\rm{PW92}}\right|+10^{-18}}$ 
    of the derivatives 
    $V_{\rm{C}}=\frac{\partial\epsilon_{\rm{C}}}{\partial\rho_{\alpha}}+
    \frac{\partial\epsilon_{\rm{C}}}{\partial\rho_{\beta}}$ 
    with respect to PW92 as a function of the electron density.}
    \label{ParamErrorPlot}
\end{figure}

Fig.~\ref{ParamErrorPlot} shows the absolute deviations of the various HEG parametrizations as a function of the electron density and our models as well as the relative deviations of the derivative with respect to the electron density. The parametrization of RPAF clearly deviates significantly from PW92 due to the differences between the RPAF-data set and the QMC-values as already reported in Ref.~\citenum{BAE2024}. All other parametrizations optimized to QMC-data as well as the non-empricial Cha16Mod and Wu20 models are grouped together and exhibit energy density and potential spikes around specific density values with respect to PW92. Those spikes are caused by oscillations (i.e. sign changes inthe error due to local energy density and gradient alignments) of the model expressions with respect to the reference model PW92. The only exception is the non-empirical parametrization Cha16Mod, which (similarly to RPAF) does not oscillate around the values of PW92.

\begin{table}[H]
\begin{tabular}{lrrrrrr}
\hline
\textbf{}  & $a_1$        & $a_2$          & $a_3$            &  $k$     & $n$ & $m$\\ \hline
$c_2^{\rm{SC}}$      & 0.19019236 & 0.65500865 & $-$0.90212235    & 1.71968747 & 12 & 2\\
$c_4^{\rm{SC}}$      & 7.65182323 & 14.25718835  & $-$21.88469238   & 0.12141162 & 4 & 2\\
$c_2^{\rm{ADV}}$      & 0.04355354 & 1.67662485 & 0.53556295    &  0.52105089 & 4 & 2 \\
$c_4^{\rm{ADV}}$      & 2.80333053 & $-$6.76264294  & 4.41569706   &  $-$1.44830945 & 4 &2 \\
$c_2^{\rm{CA}}$      & 1.71631827 & $-$5.93272264 & $-$5.45385818     & $-$0.33452783 & 4 & 2\\
$c_4^{\rm{CA}}$      & 5.06423233 & $-$9.06037063  & 4.89057419    & $-$1.81771071  & 4 & 2\\
\end{tabular}
\caption{Model ($n$ and $m$) and fitting parameters ($a_1$, $a_2$, $a_3$, $k$) for the exponential spin-interpolation (Eq.~\ref{ExpoAnsatz}) of the Model2 parametrization, Eq.~(\ref{model2}), optimized for the spin-polarized QMC data sets SC~\cite{SND2013,ZLC2002}, ADV~\cite{ADV2023,ADV2023unpol} and CA~\cite{CA1980}.}
\label{Model2Params}
\end{table}

\begin{table}[H]
\begin{tabular}{lrrrrrr}
\hline
\textbf{} & VWN   & PW92  & Cha16Mod & Wu20  & Model1 & Model2 \\ \hline
SC        & 0.215 & 0.171 & 0.407    & 0.312 & 0.087  & 0.015  \\
ADV       & 0.207 & 0.184 & 0.616    & 0.278 & 0.186  & 0.009  \\
CA        & 0.108 & 0.108 & 0.554    & 0.284 & 0.201  & 0.044  
\end{tabular}
\caption{Root mean square errors evaluated for different parametrizations of the correlation energy per electron together with the two model expressions from this work. The errors are presented in mH and evaluated over the spin-polarized QMC data sets SC~\cite{SND2013,ZLC2002}, ADV~\cite{ADV2023,ADV2023unpol} and CA~\cite{CA1980}. The errors for ADV and CA are evaluated only for the para- and ferromagnetic case.}
\label{RMS_Parametrizations}
\end{table}

\section{Computational Details}

We have implemented exchange-correlation energy densities (per electron) of the local and (meta) generalized gradient approximations (LDA, GGA and MGGA) as well as long-range corrected hybrids (LR) with the symbolic algebra library SymPy~\cite{Sympy}. Analytic first and second order derivatives are generated analytically and transformed into numerical python functions (``lambdified'') via common subexpression elimination for the simulation of the self-consistent field and linear-response properties for finite molecular systems with PySCF~\cite{PySCF} (see (LC)LDA/(LC)GGA/MGGA/.ipynb in the SI). The performance of our two model expressions Eq.~(\ref{model1}) and~(\ref{model2}), fitted to the SC~\cite{SND2013,ZLC2002} and ADV~\cite{ADV2023,ADV2023unpol} QMC data sets, are compared to the currently used parametrisations VWN-5~\cite{VWN}, PW92~\cite{PW92}, the non-empirical ModCha16~\cite{Cha16,ModCha16} and the asymptotic interpolation Wu20~\cite{Wu20}. The effects induced by a gradient-dependent enhancement factor were investigated for the non-empirical PBE~\cite{PBE} and Cha20~\cite{ModCha16,Cha20x} as well as the non-empirical MGGA r2SCAN~\cite{r2scan} and TPSS~\cite{TPSS} functionals. Furthermore, long-range corrected hybrid functionals~\cite{Savin,ITYH2001} for LDA and PBE were non-empirically tuned~\cite{KSB2012} via the optimization of the range-separation parameter $\omega$ in combination with an attenuated short-range exchange functional~\cite{SRLDAX,SRGGAX}. All implementations were adjusted to match the numerical results obtained from the LibXC~\cite{LibXC} library with an error less than $10^{-8}~\rm{a.u.}$. This was achieved either by adopting certain variants of analytic expression, used in LibXC to ensure numerical stability (see, e.g.,~the LibXC version of the Wu20 parametrization~\cite{tran2026semi}) or by eliminating numerical noise after the evaluation of the lambdified expressions. The latter approach was used for the implementation of TPSS and the short-range attenuated exchange functional. Here, the original analytic expressions were implemented instead of the LibXC variants. Furthermore, the spin-scaling relation for exchange functionals was implemented exactly for every expression, such that second derivatives with respect to two distinct spin channels are analytically and hence numerically zero on the grid. Values from LibXC for mixed second derivatives for distinct spin channels of the exchange functional on a numerical grid are small, but non-zero. Those small differences seem not to affect practical calculations of excitation energies via linear response TDDFT, where LibXC and our implementation deliver results comparable with the PySCF package.  \\

All exchange-correlation functionals are implemented in their spin-resolved form $E[\rho_{\alpha},\rho_{\beta};\epsilon_{\rm{XC}}^{\rm{HEG}}]$ with variable energy-density parametrizations for the homogenous electron gas $\epsilon_{\rm{XC}}^{\rm{HEG}}$. Therefore, all self-consistent-field calculations are performed in the unrestricted Kohn--Sham formalism with experimental geometries from the NISTs Computational Chemistry Comparison and Benchmark DataBase~\cite{NIST_CCCBDB_2022}. The convergence behaviour and the spin contamination of closed and open-shell electronic structures seems not to be affected by the choice of the HEG parametrization with the only exception given by the RPAF parametrization. All open-shell calculations based on this parametrization failed to converge. This instability might be caused by unphysical oscillations (see Fig.~1S in the SI) in the parametrization for certain pairs of density and spin-polarization values. \\

In the result section we compare different (LC)GGA and MGGA models for various HEG parametrizations $\epsilon_{\rm{C}}^{\rm{HEG}}$ as indicated by the notation $E_{\rm{C}}[\epsilon_{\rm{C}}^{\rm{HEG}}]$, e.g. PBE[PW92] for the original PBE version. Deviations induced by differences in the parametrization of the homogenous electron gas are evaluated in three ways. Firstly, relative density and potential differences of the $\mathrm{SO}_2$ molecule on its molecular grid are depicted as distributions with respect to reference density values. $\mathrm{SO}_2$ was chosen because it exemplifies significant shifts in the linear-response excitation energies, induced by variations of the HEG parametrization for all functional classes. Secondly, deviations in the adiabatic ionization potential, electron affinities and the singlet triplet gap of $\mathrm{SO}_2$ are tabulated (geometries were optimized with the respective HEG parametrization and electronic energies were corrected by the zero point energy contribution). And thirdly, maxmimal and mean absolute differences of the first ten singlet excitations of linear response TDDFT calculations, with and without diffuse basis functions, for various small molecules with experimental ground-state geometries are tabulated. The excited states were not assigned by their electronic character but by the energetic ordering, hence the tabulated differences should be regarded as a lower bound. 

\section{Results}
\subsection{Local-Spin-Density Approximation}

Local-spin-density approximations~\cite{BH1972} of the exchange-correlation energy,
\begin{equation}
    E_{\rm{XC}}^{\rm{LDA}} = \int (\rho_{\alpha}+\rho_{\beta})\epsilon_{\rm{XC}}(\rho_\alpha,\rho_\beta)\mathrm{d}\mathbf{r}
\end{equation}
weight every density value $\rho_{\alpha}(\mathbf{r})+\rho_{\beta}(\mathbf{r})$ by the energy density per electron as a function of the spin-resolved electron density. The local correlation potential for the spin channel $\sigma\in\{\alpha,\beta\}$ is given by 
\begin{equation}
    V^{\sigma}_{\rm{C}}(\mathbf{r}) = \epsilon_{\rm{C}}(\mathbf{r}) + (\rho_\alpha+\rho_\beta)\frac{\partial\epsilon_{\rm{C}}(\mathbf{r})}{\partial\rho_\sigma}.
\end{equation} 
All non-empirical LDA functionals~\cite{VWN,PW92,ModCha16,Wu20} studied in this work select the energy density of the HEG $\epsilon_{\rm{XC}}=\epsilon^{\rm{HEG}}_{\rm{XC}}$. Practical simulations necessitate analytical closed form expressions for $\epsilon_{\rm{XC}}(\rho_\alpha,\rho_\beta)$, which are not known for the correlation contribution of the HEG. Hence, practical simulations rely on parametrizations interpolating between spin-polarized QMC results~\cite{CA1980,ADV2023,ADV2023unpol,SND2013,ZLC2002} and extrapolating to the analytically known high- and low-density limits~\cite{Loos2016}. \\

\begin{figure}[H]
    \centering
    \includegraphics[width=0.8\textwidth]{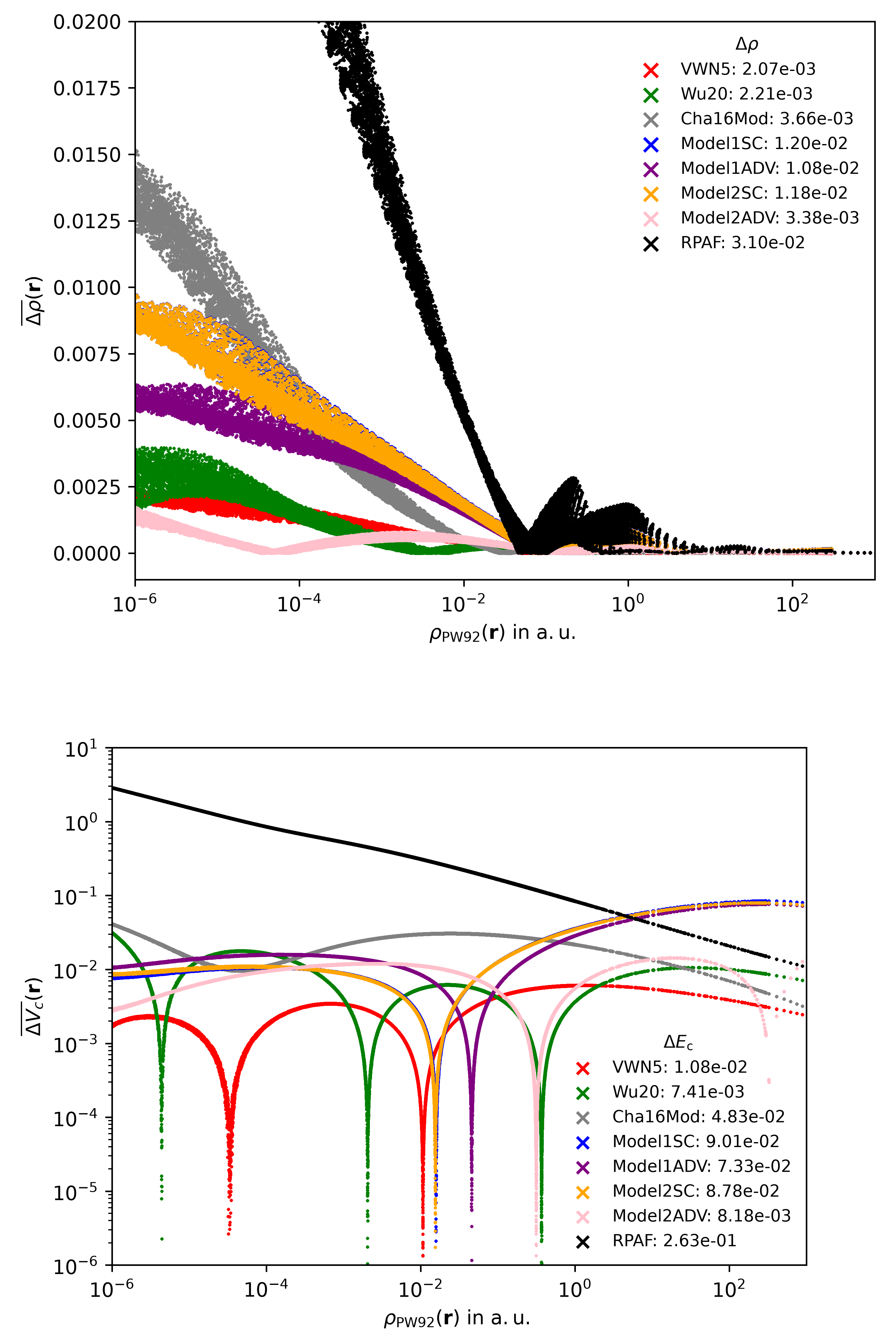}
    \captionsetup{font=small}
    \caption{Top: Local absolute relative electron density deviations
    $\overline{\Delta\rho}=
    \left|\frac{\rho[\epsilon_{\rm{C}}]-
    \rho[\epsilon_{\rm{C}}^{\rm{PW92}}]}
    {\rho[\epsilon_{\rm{C}}^{\rm{PW92}}]+10^{-18}}\right|$
    for $\rm{SO}_2$ at its experimental geometry~\cite{herzberg1966electronic}
    and the integrated absolute density deviation
    $\Delta\rho=\int\left|\rho[\epsilon_{\rm{C}}]-
    \rho[\epsilon_{\rm{C}}^{\rm{PW92}}]\right|\mathrm{d}\mathbf{r}$.
    Bottom: Local absolute relative correlation potential deviations
    $\overline{\Delta V_{\rm{C}}}=
    \frac{\left|V_{\rm{C}}[\epsilon_{\rm{C}}]-
    V_{\rm{C}}[\epsilon_{\rm{C}}^{\rm{PW92}}]\right|}
    {\left|V_{\rm{C}}[\epsilon_{\rm{C}}^{\rm{PW92}}]\right|+10^{-18}}$
    and the integrated absolute correlation energy density deviation
    $\Delta E_{\rm{C}}=\int\rho\left|\epsilon_{\rm{C}}-
    \epsilon_{\rm{C}}^{\rm{PW92}}\right|\mathrm{d}\mathbf{r}$.}
    \label{LDA_Density_Potential_Error}
\end{figure}

The relative density differences for $\mathrm{SO}_2$ as a distribution over the density values with respect to PW92 are shown in Fig.~\ref{LDA_Density_Potential_Error} on the left side. Density differences are increasing for all parametrizations in the low-density regime, where RPAF exhibits the greatest deviations, followed by Cha16Mod. The integrated density differences are well below one electron count and between $10^{-3}$ for VWN5 and Wu20 and $10^{-2}$ for the newly introduced model parametrizations and RPAF. The relative potential differences, depicted in Fig.~\ref{LDA_Density_Potential_Error}, clearly match the patterns of the potential differences evaluated for corresponding density values in Fig.~\ref{ParamErrorPlot}. The RPAF and Cha16Mod potentials differ globally from the PW92 potential, whereas all other parametrizations seems to oscillate around the reference values. This oscillatory behaviour of the potential might lead to an error cancellation in the density distribution that could explain the differences of the order of magnitude between the correlation energy of RPAF with all other parametrizations.

\begin{table}[H]
\small
\begin{tabular}{lcccccccc}
\hline
          & PW92   & $\rm{Model1}^{\rm{SC}}$ & $\rm{Model1}^{\rm{ADV}}$ & $\rm{Model2}^{\rm{SC}}$  & $\rm{Model2}^{\rm{ADV}}$ & Cha16Mod & Wu20 & VWN5    \\ \hline\hline
IP        & 0.4481 & 0.4481 & 0.4484 & 0.4478 & 0.4499 & 0.4464 & 0.4485 & 0.4482 \\
EA        & 0.0460 & 0.0458 & 0.0461 & 0.0461 & 0.0454 & 0.0453 & 0.0455 & 0.0461 \\
$\Delta_{\rm{ST}}$  & 0.1100 & 0.1107 & 0.1107 & 0.1098 & 0.1131 & 0.1090 & 0.1112 & 0.1099 \\\hline
\end{tabular}
\caption{Adiabatic ionization potential $IP$, electron affinity $EA$ and singlet-triplet gap $\Delta_{\rm{ST}}$ (in units of Hartree) for geometries (optimized via Ref.~\citenum{10.1063/1.4952956}) of $\rm{S}\rm{O}_2$ and analytically determined zero point energy corrections (evaluated by the thermo-chemistry extention of PySCF~\cite{PySCF}). Calculations are performed with LSDA/ma-def2-TZVP for different HEG correlation energy density parametrizations.}
\label{Adiabatic_LDA}
\end{table}

The adiabatic ionization potential, electron affinity and the singlet triplet gap for $\mathrm{SO}_2$ in Tab.~\ref{Adiabatic_LDA} are evaluated within a $\Delta$SCF scheme as energy differences. Deviations in the energy values for various HEG parametrizations appear of the order of $10^{-3}~\rm{a.u.}$. This resilience indicates that the  electron density deviations shown in Fig.~\ref{LDA_Density_Potential_Error} and their effect on the equilibrium geometries, their associated electronic energies and the local curvatures on the potential energy surfaces seems to be systematic in nature, such that effective error cancellations in energy differences occur. \\

The effect of variations in the HEG parametrization on TDDFT excitation energies are listed for various small molecules with experimental geometries in Tab. S1 of the SI. For every system the ten lowest singlet excitations and their difference to the PW92 reference were evaluated. The maximal difference between excitation energies in energetic order are listed as well as the mean absolute difference. Typical differences with respect to PW92 are of the order of 0.01--0.001~eV. \\

The excitation energies obtained with the RPAF and Model 2 parametrization behave differently. In calculations of this kind we observe system-specific, parametrization-induced response anomalies (abbreviated as PIRAs in the following), defined as excitation energy differences exceeding 0.1~eV, in some cases. They can occur with or without applying diffuse basis sets and seem to affect only certain excited states, since the mean absolute differences are comparable to the other parametrizations. The discussion for plausible causes of PIRAS are presented in the section 4.5.

\subsection{Generalized-Gradient Approximation}

Generalized-gradient approximations of the form 
\begin{equation}
    E_{\rm{C}}^{\rm{GGA}} = \int f_{\rm{C}}([\epsilon_{\rm{C}}];\rho_\alpha,\rho_\beta,\gamma_{\alpha\alpha},\gamma_{\alpha\beta},\gamma_{\beta\beta})\mathrm{d}\mathbf{r}
\end{equation}
enhance the local correlation energy density either by multiplication (e.g. Cha20~\cite{ModCha16})
\begin{equation}
    f_{\rm{C}} =  (\rho_{\alpha}+\rho_{\beta})\epsilon_{\rm{C}}(\rho_\alpha,\rho_\beta)F([\epsilon_{\rm{C}}];\gamma_{\alpha\alpha},\gamma_{\alpha\beta},\gamma_{\beta\beta},\rho_\alpha,\rho_\beta)
    \label{Cha20enhancement}
\end{equation}
or by addition (e.g. PBE~\cite{PBE})
\begin{equation}
    f_{\rm{C}} =  (\rho_{\alpha}+\rho_{\beta})\epsilon_{\rm{C}}(\rho_\alpha,\rho_\beta)+F([\epsilon_{\rm{C}}];\gamma_{\alpha\alpha},\gamma_{\alpha\beta},\gamma_{\beta\beta},\rho_\alpha,\rho_\beta)
    \label{PBEenhancement}
\end{equation}
of a quantity $F$. This quantity is itself a functional of the local exchange--correlation energy density, and a function of the reduced gradients~\cite{Lehtola2020} $\gamma_{\sigma\sigma'}=\nabla\rho_\sigma(\mathbf{r})\nabla\rho_{\sigma'}(\mathbf{r})$ and the spin resolved electron densities $\rho_\sigma(\mathbf{r})$. The corresponding correlation potential~\cite{Pople1992} $V_{\rm{C}}^{\sigma}(\mathbf{r})$ for the spin-channels $\sigma\neq\sigma'$
\begin{equation}
V_{\rm{C}}^{\sigma}(\mathbf{r})
=
\frac{\partial f_{\rm{C}}}{\partial \rho_\sigma}
-2\,\nabla\cdot\left(
\frac{\partial f_{\rm{C}}}{\partial \gamma_{\sigma\sigma}}
\nabla\rho_\sigma
\right)
-\nabla\cdot\left(
\frac{\partial f_{\rm{C}}}{\partial \gamma_{\sigma\sigma'}}
\nabla\rho_{\sigma'}
\right)
\label{GGAPotential}
\end{equation}
extends the LDA like term $\frac{\partial f_{\rm{C}}}{\partial \rho_\sigma}$ through corrections from the gradient-dependent energy density $f_{\rm{C}}$,
\begin{equation}
\nabla\frac{\partial f_{\rm{C}}}{\partial \gamma_{\sigma\sigma^{\prime}}} = 
\begin{pmatrix}
\frac{\partial^2 f_{\rm{C}}}{\partial\rho_{\alpha}\partial\gamma_{\sigma\sigma^{\prime}}}\frac{\partial\rho_{\alpha}}{\partial x}
+\frac{\partial^2 f_{\rm{C}}}{\partial\rho_{\beta}\partial\gamma_{\sigma\sigma^{\prime}}}\frac{\partial\rho_{\beta}}{\partial x}
+\frac{\partial^2 f_{\rm{C}}}{\partial\gamma_{\alpha\alpha}\partial\gamma_{\sigma\sigma^{\prime}}}\frac{\partial\gamma_{\alpha\alpha}}{\partial x}
+\frac{\partial^2 f_{\rm{C}}}{\partial\gamma_{\alpha\beta}\partial\gamma_{\sigma\sigma^{\prime}}}\frac{\partial\gamma_{\alpha\beta}}{\partial x}
+\frac{\partial^2 f_{\rm{C}}}{\partial\gamma_{\beta\beta}\partial\gamma_{\sigma\sigma^{\prime}}}\frac{\partial\gamma_{\beta\beta}}{\partial x}\\
\frac{\partial^2 f_{\rm{C}}}{\partial\rho_{\alpha}\partial\gamma_{\sigma\sigma^{\prime}}}\frac{\partial\rho_{\alpha}}{\partial y}
+\frac{\partial^2 f_{\rm{C}}}{\partial\rho_{\beta}\partial\gamma_{\sigma\sigma^{\prime}}}\frac{\partial\rho_{\beta}}{\partial y}
+\frac{\partial^2 f_{\rm{C}}}{\partial\gamma_{\alpha\alpha}\partial\gamma_{\sigma\sigma^{\prime}}}\frac{\partial\gamma_{\alpha\alpha}}{\partial y}
+\frac{\partial^2 f_{\rm{C}}}{\partial\gamma_{\alpha\beta}\partial\gamma_{\sigma\sigma^{\prime}}}\frac{\partial\gamma_{\alpha\beta}}{\partial y}
+\frac{\partial^2 f_{\rm{C}}}{\partial\gamma_{\beta\beta}\partial\gamma_{\sigma\sigma^{\prime}}}\frac{\partial\gamma_{\beta\beta}}{\partial y} \\
\frac{\partial^2 f_{\rm{C}}}{\partial\rho_{\alpha}\partial\gamma_{\sigma\sigma^{\prime}}}\frac{\partial\rho_{\alpha}}{\partial z}
+\frac{\partial^2 f_{\rm{C}}}{\partial\rho_{\beta}\partial\gamma_{\sigma\sigma^{\prime}}}\frac{\partial\rho_{\beta}}{\partial z}
+\frac{\partial^2 f_{\rm{C}}}{\partial\gamma_{\alpha\alpha}\partial\gamma_{\sigma\sigma^{\prime}}}\frac{\partial\gamma_{\alpha\alpha}}{\partial z}
+\frac{\partial^2 f_{\rm{C}}}{\partial\gamma_{\alpha\beta}\partial\gamma_{\sigma\sigma^{\prime}}}\frac{\partial\gamma_{\alpha\beta}}{\partial z}
+\frac{\partial^2 f_{\rm{C}}}{\partial\gamma_{\beta\beta}\partial\gamma_{\sigma\sigma^{\prime}}}\frac{\partial\gamma_{\beta\beta}}{\partial z}
\end{pmatrix}     
\end{equation}
and second-order derivatives 
\begin{equation}
\nabla\gamma_{\sigma\sigma^{\prime}} = 
\begin{pmatrix}
\partial^2_{xx}\rho_{\sigma}\partial_x\rho_{\sigma^{\prime}}+\partial_x\rho_{\sigma}\partial^2_{xx}\rho_{\sigma^{\prime}}
+\partial^2_{xy}\rho_{\sigma}\partial_y\rho_{\sigma^{\prime}}+\partial_y\rho_{\sigma}\partial^2_{xy}\rho_{\sigma^{\prime}}
+\partial^2_{xz}\rho_{\sigma}\partial_z\rho_{\sigma^{\prime}}+\partial_z\rho_{\sigma}\partial^2_{xz}\rho_{\sigma^{\prime}}\\
\partial^2_{yx}\rho_{\sigma}\partial_x\rho_{\sigma^{\prime}}+\partial_x\rho_{\sigma}\partial^2_{yx}\rho_{\sigma^{\prime}}
+\partial^2_{yy}\rho_{\sigma}\partial_y\rho_{\sigma^{\prime}}+\partial_y\rho_{\sigma}\partial^2_{yy}\rho_{\sigma^{\prime}}
+\partial^2_{yz}\rho_{\sigma}\partial_z\rho_{\sigma^{\prime}}+\partial_z\rho_{\sigma}\partial^2_{yz}\rho_{\sigma^{\prime}} \\
\partial^2_{zx}\rho_{\sigma}\partial_x\rho_{\sigma^{\prime}}+\partial_x\rho_{\sigma}\partial^2_{zx}\rho_{\sigma^{\prime}}
+\partial^2_{zy}\rho_{\sigma}\partial_y\rho_{\sigma^{\prime}}+\partial_y\rho_{\sigma}\partial^2_{zy}\rho_{\sigma^{\prime}}
+\partial^2_{zz}\rho_{\sigma}\partial_z\rho_{\sigma^{\prime}}+\partial_z\rho_{\sigma}\partial^2_{zz}\rho_{\sigma^{\prime}}
\end{pmatrix}
\end{equation}
of the spin-resolved electron densities. It should be emphasized that the connection between $v_{\rm{C}}(\mathbf{r})$ and the converged electron density is not the same as in the LSDA. The AO basis $\{\chi_\mu\}$ representation of the correlation contribution to the Fock matrix~\cite{Lehtola2020} eliminates all terms with second and higher order derivatives of the electron and the exchange correlation energy density. Nevertheless, those contributions are essential for the construction of the correlation kernel,
necessary for the determination of response properties, such as excitation energies. Therefore, local differences in $v_{\rm{C}}(\mathbf{r})$ might shed some light on the numerical results of TDDFT as well as SCF calculations. 

\begin{figure}[H]
    \centering
    \includegraphics[width=0.8\textwidth]{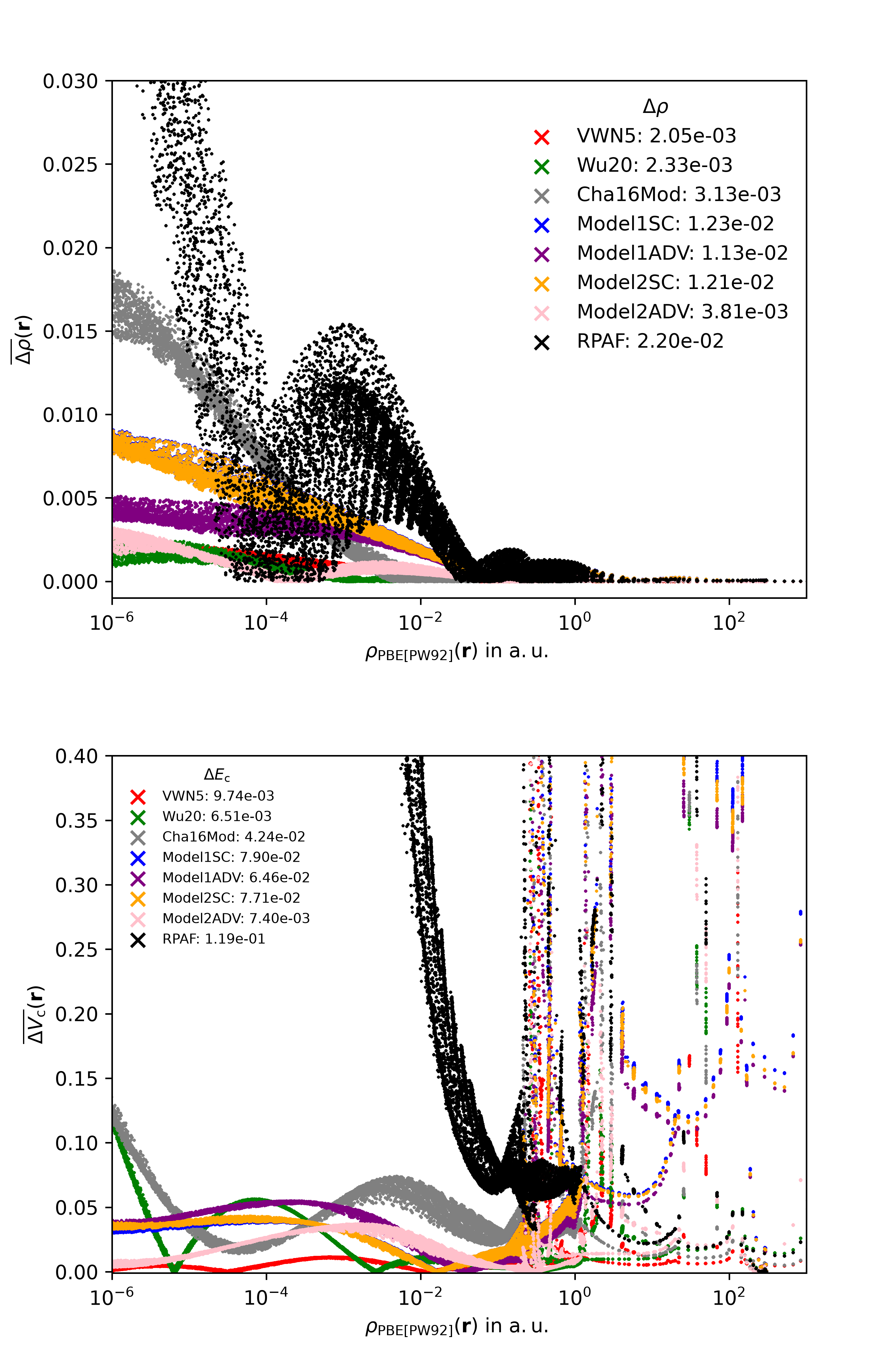}
    \captionsetup{font=small}
    \caption{Top: Local absolute relative electron density deviations
    $\overline{\Delta\rho}=
    \left|\frac{\rho[f_{\rm{C}}]-
    \rho[f_{\rm{C}}^{\rm{PBE[PW92]}}]}
    {\rho[f_{\rm{C}}^{\rm{PBE[PW92]}}]+10^{-18}}\right|$
    for $\rm{SO}_2$ at its experimental geometry~\cite{herzberg1966electronic}
    and the integrated absolute density deviation
    $\Delta\rho=\int\left|\rho[f_{\rm{C}}]-
    \rho[f_{\rm{C}}^{\rm{PBE[PW92]}}]\right|\mathrm{d}\mathbf{r}$.
    Bottom: Local absolute relative correlation potential deviations
    $\overline{\Delta V_{\rm{C}}}=
    \frac{\left|V_{\rm{C}}[f_{\rm{C}}]-
    V_{\rm{C}}[f_{\rm{C}}^{\rm{PBE[PW92]}}]\right|}
    {\left|V_{\rm{C}}[f_{\rm{C}}^{\rm{PBE[PW92]}}]\right|+10^{-18}}$
    and the integrated absolute correlation energy density deviation
    $\Delta E_{\rm{C}}=\int\left|f_{\rm{C}}-
    f_{\rm{C}}^{\rm{PBE[PW92]}}\right|\mathrm{d}\mathbf{r}$.
    $f_{\rm{C}}^{\rm{PBE}[\epsilon_{\rm{C}}^{\rm{HEG}}]}$ refers to
    the PBE-correlation-energy density for a particular HEG model
    expression (see legend).}
    \label{PBE_Density_Potential_Error}
\end{figure}

\begin{figure}[H]
    \centering
    \includegraphics[width=0.8\textwidth]{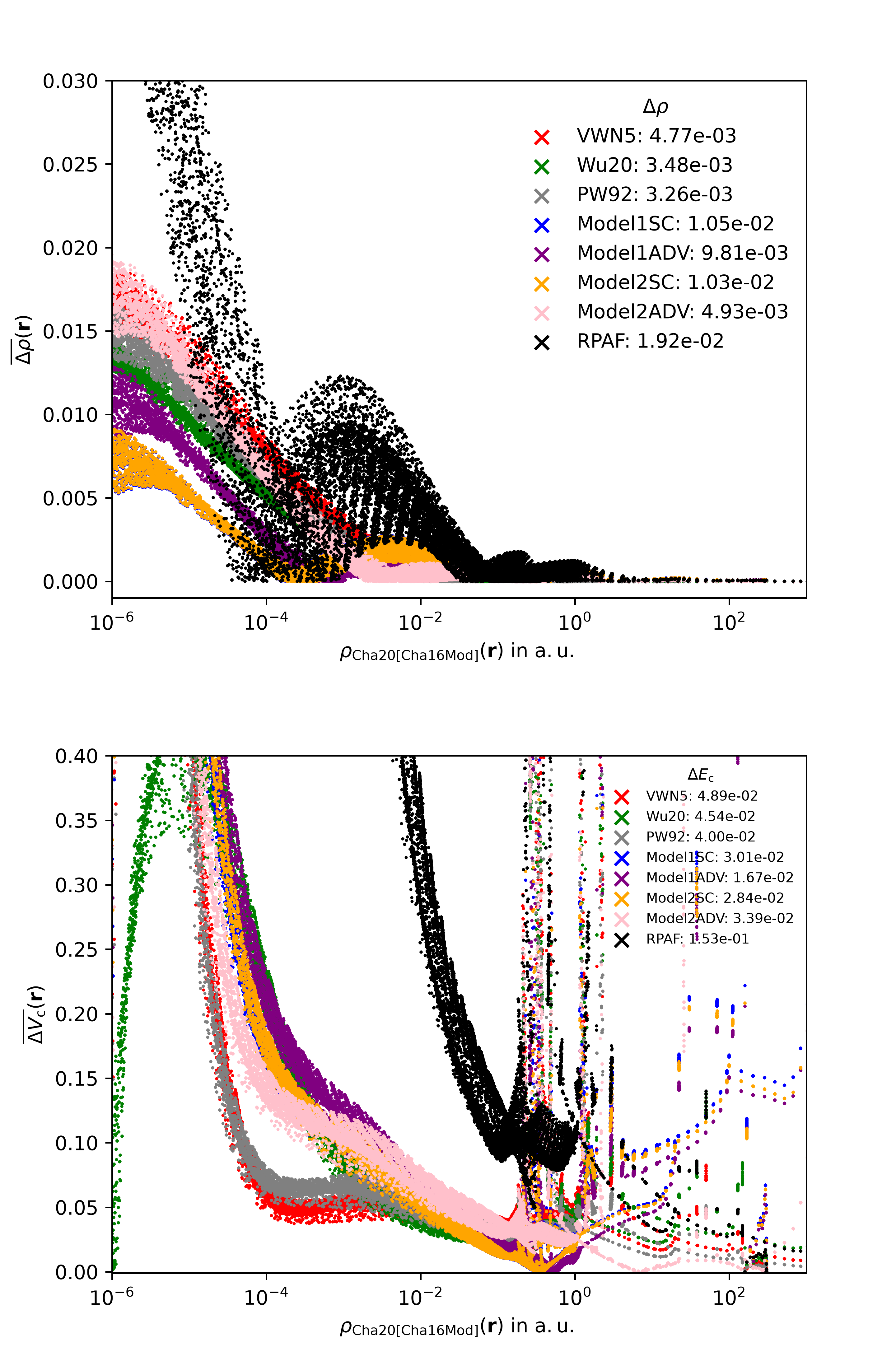}
    \captionsetup{font=small}
    \caption{Top: Local absolute relative electron density deviations
    $\overline{\Delta\rho}=
    \left|\frac{\rho[f_{\rm{C}}]-
    \rho[f_{\rm{C}}^{\rm{Cha20[Cha16Mod]}}]}
    {\rho[f_{\rm{C}}^{\rm{Cha20[Cha16Mod]}}]+10^{-18}}\right|$
    for $\rm{SO}_2$ at its experimental geometry~\cite{herzberg1966electronic}
    and the integrated absolute density deviation
    $\Delta\rho=\int\left|\rho[f_{\rm{C}}]-
    \rho[f_{\rm{C}}^{\rm{Cha20[Cha16Mod]}}]\right|\mathrm{d}\mathbf{r}$.
    Bottom: Local absolute relative correlation potential deviations
    $\overline{\Delta V_{\rm{C}}}=
    \frac{\left|V_{\rm{C}}[f_{\rm{C}}]-
    V_{\rm{C}}[f_{\rm{C}}^{\rm{Cha20[Cha16Mod]}}]\right|}
    {\left|V_{\rm{C}}[f_{\rm{C}}^{\rm{Cha20[Cha16Mod]}}]\right|+10^{-18}}$
    and the integrated absolute correlation energy density deviation
    $\Delta E_{\rm{C}}=\int\left|f_{\rm{C}}-
    f_{\rm{C}}^{\rm{Cha20[Cha16Mod]}}\right|\mathrm{d}\mathbf{r}$.
    $f_{\rm{C}}^{\rm{Cha20}[\epsilon_{\rm{C}}^{\rm{HEG}}]}$ refers to 
    the Cha20-correlation-energy density for a particular HEG model 
    expression (see legend).}
    \label{Cha20_Density_Potential_Error}
\end{figure}

\begin{table}[H]
\footnotesize
\begin{tabular}{lrrrrrrrrr}
\hline
          & PW92   & $\rm{Model1}^{\rm{SC}}$ & $\rm{Model1}^{\rm{ADV}}$ & $\rm{Model2}^{\rm{SC}}$  & $\rm{Model2}^{\rm{ADV}}$ & Cha16Mod & Wu20 & VWN5    \\ \hline\hline
IP/PBE        & 0.439 & 0.439 & 0.439 & 0.438 & 0.440 & 0.437 & 0.439 & 0.439 \\
EA/PBE        & 0.046 & 0.045 & 0.046 & 0.046 & 0.045 & 0.045 & 0.045 & 0.046 \\
$\Delta_{\rm{ST}}$/PBE & 0.101 & 0.102 & 0.102 & 0.101 & 0.104 & 0.100 & 0.102 & 0.101 \\

IP/Cha20        & 0.436 & 0.436 & 0.436 & 0.436 & 0.438 & 0.435 & 0.436 & 0.436 \\
EA/Cha20        & 0.043 & 0.043 & 0.043 & 0.043 & 0.042 & 0.042 & 0.043 & 0.043 \\
$\Delta_{\rm{ST}}$/Cha20 & 0.100 & 0.101 & 0.101 & 0.100 & 0.103 & 0.100 & 0.101 & 0.100\\\hline
\end{tabular}
\caption{Adiabatic ionization potential $IP$, electron affinity $EA$ and singlet-triplet gap $\Delta_{\rm{ST}}$ (in units of Hartree) for geometries (optimized via Ref.~\citenum{10.1063/1.4952956}) of $\rm{S}\rm{O}_2$ and analytically determined zero point energy corrections (evaluated by the thermo-chemistry extention of PySCF~\cite{PySCF}). Calculations are performed with PBE/Cha20/ma-def2-TZVP for different HEG correlation energy density parametrizations.}
\label{Adiabatic_GGA}
\end{table}

The local and integrated density errors for $\rm{PBE}[\epsilon_{\rm{C}}^{\rm{HEG}}]$ w.r.t. $\rm{PBE}[\epsilon_{\rm{C}}^{\rm{PW92}}]$ as well as for $\rm{Cha20}[\epsilon_{\rm{C}}^{\rm{HEG}}]$ w.r.t. $\rm{PBE}[\epsilon_{\rm{C}}^{\rm{Cha16Mod}}]$ are depicted on the left side of Figs.~\ref{PBE_Density_Potential_Error} and~\ref{Cha20_Density_Potential_Error}. Both the shape of the distributions and the order of the integrated errors $10^{-3}$--$10^{-2}$ are comparable between the GGA enhancements and with the LSDA results in Fig.~\ref{LDA_Density_Potential_Error}.\\

The distribution of the local correlation potential differences, depicted on the right side of Figs.~\ref{PBE_Density_Potential_Error} and~\ref{Cha20_Density_Potential_Error} are significantly enhanced in shape and magnitude compared to the LSDA case in Fig.~\ref{LDA_Density_Potential_Error}. Nevertheless, the integrated absolute correlation energy differences are lower than the LSDA values. Both distributions for PBE and Cha20 exhibit sparse peaks for intermediate and high density values above 0.1~a.u., as well as a sharp increase for the RPAF parametrization. All other parametrizations induce, through the PBE enhancement, smaller oscillating potential differences in the low density regime. The enhancement of Cha20, by contrast, leads to potential differences similar to those of RPAF but shifted into the low density regime, suggesting that this kind of GGA enhancement could be more sensitive to variations in the HEG parametrization than PBE.\\

Both GGA enhancements are not sensitive to changes in the HEG parametrization (for the considered examples, excluding the RPAF parametrization) with respect to adiabatic ionization potentials, electron affinities and singlet triplet gaps listed in Tab.~\ref{Adiabatic_GGA}. PIRAS similar in magnitude as in the LSDA case (Tab.~S1 in the SI) are appearing both for PBE and Cha20 as listed in Tab.~S2 and Tab.~S3 in the SI. The reference parametrization in LSDA and PBE is PW92, and in both cases, PIRAS appear only for certain systems using the Model 2 ADV and RPAF parametrization. Diffuse basis sets seems to enhance the number of PIRAS especially for the RPAF parametrization, which might be caused by a basis-set-dependent enhanced representation of the low density regime.\\

PIRAS for Cha20 with Cha16Mod as the reference parametrization are occurring for more systems and additionally with the application of Model 1, optimized for the SC and ADV data sets. This increased sensitivity might on the one hand be linked to more pronounced differences between the model parametrizations with respect to Cha16Mod compared to PW92. And on the other hand, they could be caused by the multiplicative GGA enhancement design, Eq.~(\ref{Cha20enhancement}) in Cha20 compared to the additive one, Eq.~(\ref{PBEenhancement}) in PBE.\\

\subsection{Meta-Generalized-Gradient-Approximation}

The meta-generalized-gradient approximation r2SCAN~\cite{r2scan}
\begin{equation}
    E_{\rm{C}}^{\rm{MGGA}} = \int f_{\rm{C}}([\epsilon_{\rm{C}}];\rho_\alpha,\rho_\beta,\gamma_{\alpha\alpha},\gamma_{\alpha\beta},\gamma_{\beta\beta},\tau_\alpha,\tau_\beta)\mathrm{d}\mathbf{r}
\end{equation}
 extends the functional dependency of the correlation energy to the (occupied) spin-orbital-dependent, kinetic energy densities $\tau_\sigma[\{\phi_i^\sigma\}] = \frac{1}{2}\sum_i |\nabla\phi^{\sigma}_i(\mathbf{r})|^2$. The minimization of the electronic energy with respect to the electron density (as required in standard Kohn--Sham theory) would necessitate the determination of optimized-effective-potentials~\cite{AK2003} due to the implicit dependence of the kinetic-energy density on the electron density. Typically, this step is circumvented by the minimization of the electronic energy over the set of occupied spin-orbitals within generalized Kohn--Sham theory~\cite{GNGK2020}. The corresponding generalized correlation potential
 \begin{equation}
    \hat{V}^{\sigma}_{\rm{C},i} = \left.\frac{\delta E_{\rm{C}}}{\delta \rho_\sigma}\right|_{\tau_{\sigma}}  -\frac{1}{2}\nabla\cdot\left(\left.\frac{\delta E_{\rm{C}}}{\delta\tau_{\sigma}}\right|_{\rho_{\sigma},\gamma_{\sigma\sigma'}}\nabla\right)     
 \end{equation}
 extends the local GGA-like potential, Eq.~(\ref{GGAPotential}), by a semi-local, differential operator. 
 
\begin{figure}[H]
    \centering
    \includegraphics[width=0.8\textwidth]{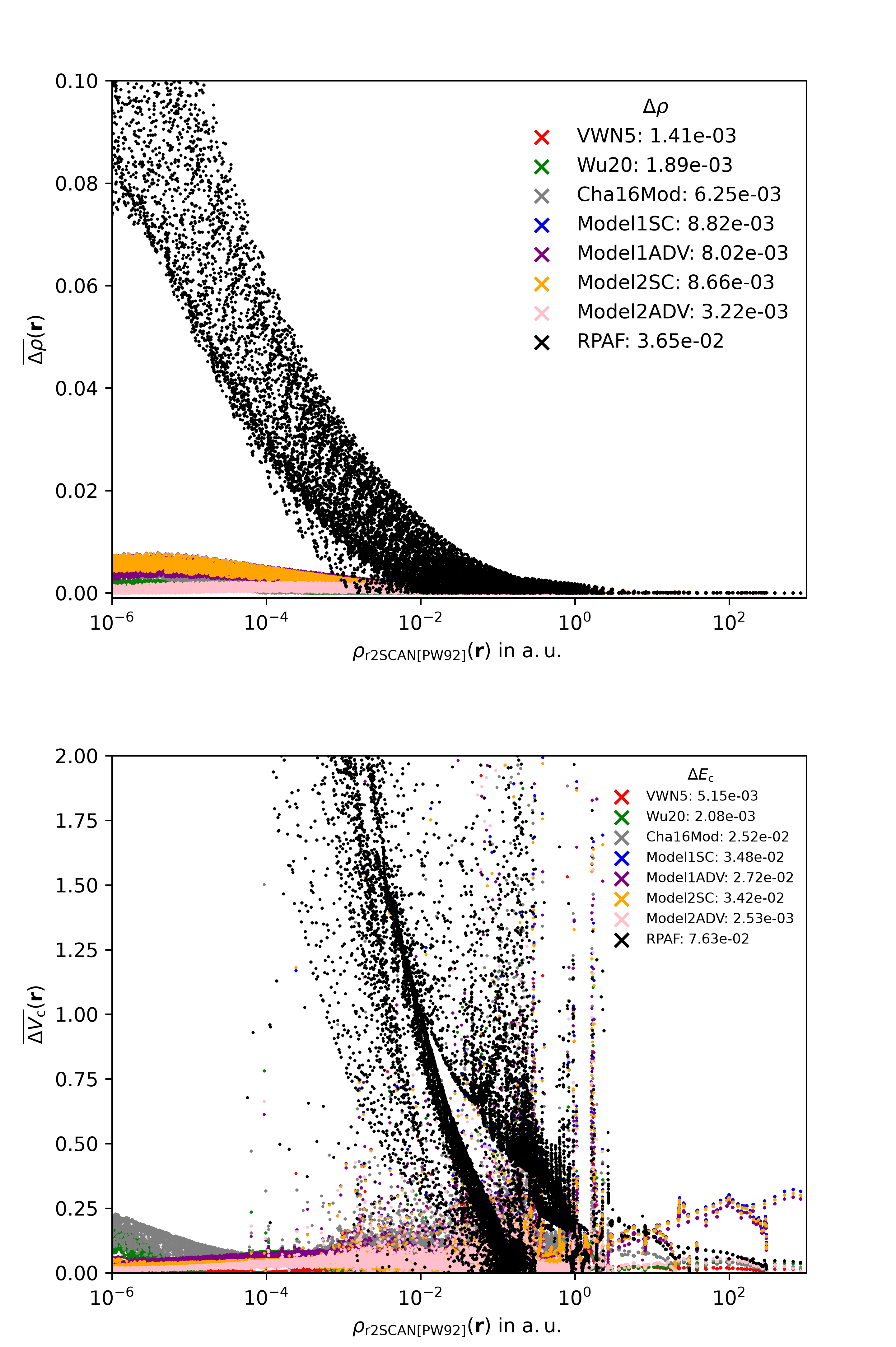}
    \captionsetup{font=small}
    \caption{Top: Local absolute relative electron density deviations
    $\overline{\Delta\rho}=
    \left|\frac{\rho[f_{\rm{C}}]-
    \rho[f_{\rm{C}}^{\rm{r2SCAN[PW92]}}]}
    {\rho[f_{\rm{C}}^{\rm{r2SCAN[PW92]}}]+10^{-18}}\right|$
    for $\rm{SO}_2$ at its experimental geometry~\cite{herzberg1966electronic}
    and the integrated absolute density deviation
    $\Delta\rho=\int\left|\rho[f_{\rm{C}}]-
    \rho[f_{\rm{C}}^{\rm{r2SCAN[PW92]}}]\right|\mathrm{d}\mathbf{r}$.
    Bottom: Local absolute relative correlation potential deviations
    $\overline{\Delta V_{\rm{C}}}=
    \frac{\left|V_{\rm{C}}[f_{\rm{C}}]-
    V_{\rm{C}}[f_{\rm{C}}^{\rm{r2SCAN[PW92]}}]\right|}
    {\left|V_{\rm{C}}[f_{\rm{C}}^{\rm{r2SCAN[PW92]}}]\right|+10^{-18}}$
    and the integrated absolute correlation energy density deviation
    $\Delta E_{\rm{C}}=\int\left|f_{\rm{C}}-
    f_{\rm{C}}^{\rm{r2SCAN[PW92]}}\right|\mathrm{d}\mathbf{r}$.
    $f_{\rm{C}}^{\rm{r2SCAN}[\epsilon_{\rm{C}}^{\rm{HEG}}]}$ refers to
    the r2SCAN-correlation-energy density for a particular HEG model
    expression (see legend).}
    \label{r2SCAN_Density_Potential_Error}
\end{figure}

\begin{figure}[H]
    \centering
    \includegraphics[width=0.8\textwidth]{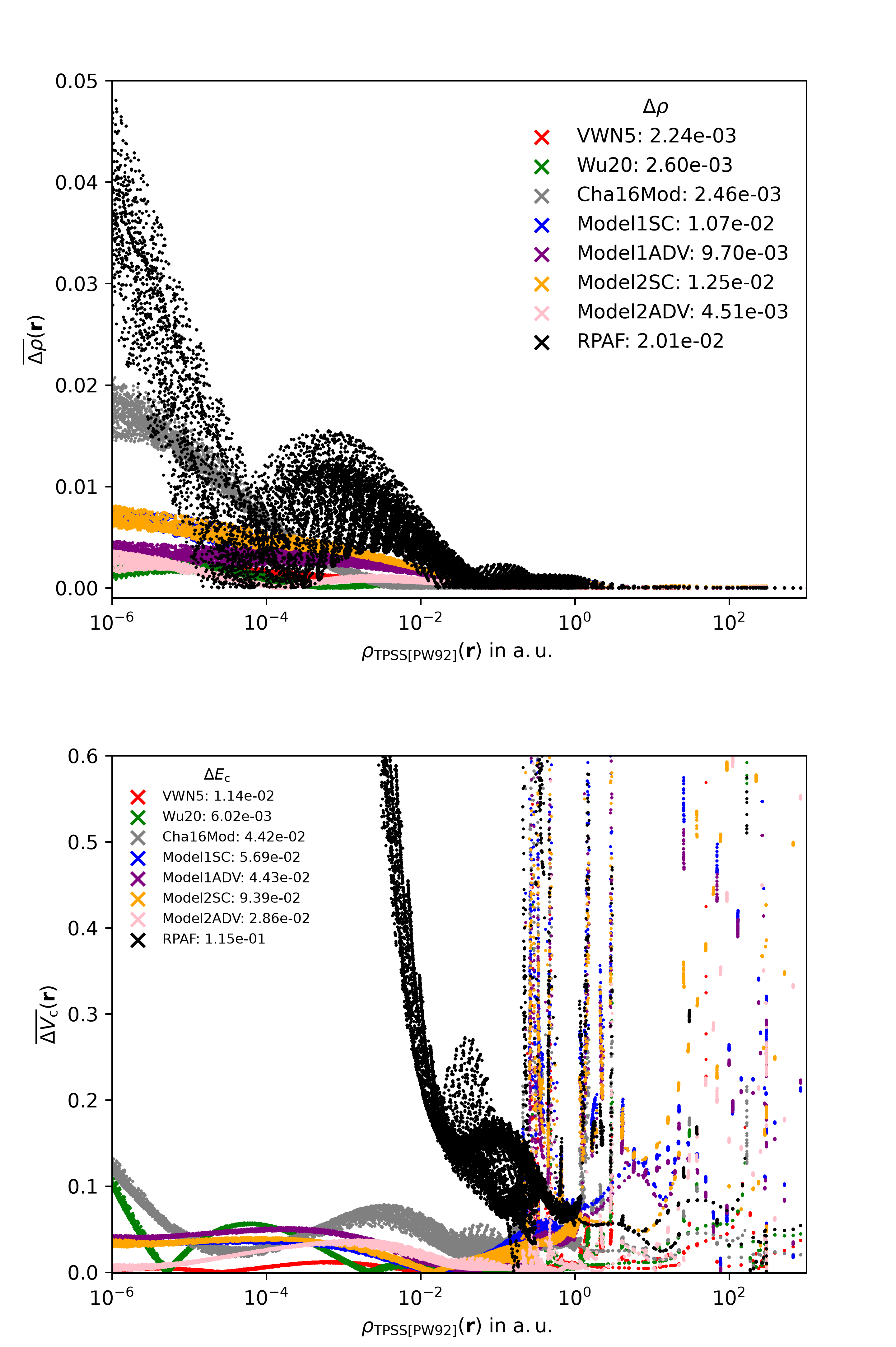}
    \captionsetup{font=small}
    \caption{Top: Local absolute relative electron density deviations
    $\overline{\Delta\rho}=
    \left|\frac{\rho[f_{\rm{C}}]-
    \rho[f_{\rm{C}}^{\rm{TPSS[PW92]}}]}
    {\rho[f_{\rm{C}}^{\rm{TPSS[PW92]}}]+10^{-18}}\right|$
    for $\rm{SO}_2$ at its experimental geometry~\cite{herzberg1966electronic}
    and the integrated absolute density deviation
    $\Delta\rho=\int\left|\rho[f_{\rm{C}}]-
    \rho[f_{\rm{C}}^{\rm{TPSS[PW92]}}]\right|\mathrm{d}\mathbf{r}$.
    Bottom: Local absolute relative correlation potential deviations
    $\overline{\Delta V_{\rm{C}}}=
    \frac{\left|V_{\rm{C}}[f_{\rm{C}}]-
    V_{\rm{C}}[f_{\rm{C}}^{\rm{TPSS[PW92]}}]\right|}
    {\left|V_{\rm{C}}[f_{\rm{C}}^{\rm{TPSS[PW92]}}]\right|+10^{-18}}$
    and the integrated absolute correlation energy density deviation
    $\Delta E_{\rm{C}}=\int\left|f_{\rm{C}}-
    f_{\rm{C}}^{\rm{TPSS[PW92]}}\right|\mathrm{d}\mathbf{r}$.
    $f_{\rm{C}}^{\rm{TPSS}[\epsilon_{\rm{C}}^{\rm{HEG}}]}$ refers to
    the TPSS-correlation-energy density for a particular HEG model
    expression (see legend).}
    \label{TPSS_Density_Potential_Error}
\end{figure}

\begin{table}[]
\footnotesize
\begin{tabular}{lrrrrrrrr}
\hline
          & PW92 & $\rm{Model1}^{\rm{SC}}$   & $\rm{Model1}^{\rm{ADV}}$ & $\rm{Model2}^{\rm{SC}}$ & $\rm{Model2}^{\rm{ADV}}$ & Cha16Mod & Wu20 & VWN5      \\ \hline
IP/r2SCAN        & 0.442  & 0.442 & 0.442 & 0.441 & 0.443 & 0.441 & 0.442 & 0.442 \\
EA/r2SCAN        & 0.047 & 0.047 & 0.047 & 0.047 & 0.047  & 0.046 & 0.047 & 0.047 \\
$\Delta_{\rm{ST}}$/r2SCAN & 0.098 & 0.099 & 0.099 & 0.098 & 0.098 & 0.099 & 0.098 &  0.098 \\ 

IP/TPSS        & 0.438  & 0.438 & 0.439 & 0.438 & 0.440 & 0.436 & 0.439 & 0.438 \\
EA/TPSS        & 0.046 & 0.046 & 0.046 & 0.046 & 0.045  & 0.045 & 0.045 & 0.046 \\
$\Delta_{\rm{ST}}$/TPSS & 0.099 & 0.099 & 0.099 & 0.098 & 0.102  & 0.097  &  0.100  & 0.098  \\ 

\hline
\end{tabular}
\caption{Adiabatic ionization potential $IP$, electron affinity $EA$ and singlet-triplet gap $\Delta_{\rm{ST}}$ (in units of Hartree) for geometries (optimized via Ref.~\citenum{10.1063/1.4952956}) of $\rm{S}\rm{O}_2$ and analytically determined zero point energy corrections (evaluated by the thermo-chemistry extention of PySCF~\cite{PySCF}). Calculations are performed with r2SCAN/TPSS/ma-def2-TZVP for different HEG correlation energy density parametrizations.}
\label{Adiabatic_MGGA}
\end{table}

 The electron density differences for $\rm{r2SCAN}[\epsilon_{\rm{C}}^{\rm{HEG}}]$ w.r.t. $\rm{r2SCAN}[\epsilon_{\rm{C}}^{\rm{PW92}}]$ and $\rm{TPSS}[\epsilon_{\rm{C}}^{\rm{HEG}}]$ w.r.t. $\rm{TPSS}[\epsilon_{\rm{C}}^{\rm{PW92}}]$ are depicted on the left side of Figs.~\ref{r2SCAN_Density_Potential_Error} and~\ref{TPSS_Density_Potential_Error}. The integrated density errors are comparable to the GGA case  for both MGGAs. As can be seen from the density distributions, RPAF shows the largest deviation, predominantly in the low-density regime. The shape of the TPSS density and potential distribution resembles those of PBE in Fig.~\ref{PBE_Density_Potential_Error}. This might be explained by the analytic design of TPSS, which is a functional of PBE and hence enhances its distributions without significantly changing its shapes. This is not the case for r2SCAN and can be seen in the deviation of the potential differences between both MGGAs. Again both integrated absolute correlation energy differences are comparable between the MGGAs and the GGAs. \\
 
 The discussed local differences in the electron density and correlation potential does not seem to affect the adiabatic ionization potentials, electron affinities and singlet--triplet gaps für $\rm{SO}_2$, listed in Tab.~S4 in the SI. All values, calculated with various HEG parametrizations inserted into the MGGA functionals TPSS and r2SCAN, are comparable within $\sim$~1mH. \\

The effect of HEG variations on linear response TDDFT singlet excitation energies for TPSS and r2SCAN with respect to PW92 are listed in Tab.~S4 and Tab.~S5 in the SI. Both MGGA functionals exhibit higher numbers of PIRAs of the order of 0.1~eV, compared to the LDA and GGA functionals. They occur not only for RPAF and the Model 2 trained on the ADV data set but also for the Model 1 expression, trained on both QMC data sets, as well as Wu20. Both, the increase in the number of molecular systems and parametriztions with PIRAs seems to indicate that the MGGA enhancements investigated are more sensitive to variations in the HEG parametrization for response properties than GGAs. This result correlates with the enhanced local correlation differences discussed and shown in Figs.~\ref{r2SCAN_Density_Potential_Error} and~\ref{TPSS_Density_Potential_Error}.

\subsection{Optimally-Tuned Long-Range Corrected Hybrids}

Long-range corrected hybrid functional approximations~\cite{ITYH2001} rely on the separation of the inter-electron distance $r=|\mathbf{r}-\mathbf{r'}|$ within the exchange energy 
\begin{equation}
    E_{\rm{X}}[\{\phi_i^{\sigma}\}] = E_{\rm{X,sr}}[\rho_{\alpha},\rho_{\beta},\gamma_{\alpha\alpha},\gamma_{\alpha\beta},\gamma_{\beta\beta};\mu]+E_{\rm{X,lr}}[\{\phi_i^{\sigma}\};\mu]
\end{equation}
into a semi-local, short-range contribution, $E_{\rm{X,sr}}$, and the non-local, long-range exact exchange contribution
\begin{equation}
    E_{\rm{X,lr}} = -\frac{1}{2}\sum_{\sigma}\sum_{i,j}\int\int\frac{\phi_i^{\sigma}(\mathbf{r})\phi_j^{\sigma}(\mathbf{r'})\rm{erf}(\mu r)\phi_i^{\sigma}(\mathbf{r'})\phi_j^{\sigma}(\mathbf{r})}{r}\mathrm{d}\mathbf{r}\mathrm{d}\mathbf{r'}.
\end{equation}
 The range-separation in this work is determined by the parameter $\mu$ through the error-function $\rm{erf}(\mathbf{r};\mu)$. The range-separation parameter can be non-empirically tuned~\cite{KSB2012} by minimization of the loss function  
\begin{equation}
    J(\mu) = |\epsilon^{\mu}_{\rm{HOMO}}+E^{\mu}[N-1]-E^{\mu}[N]|,
\end{equation}
which approximately equalizes the HOMO energy $\epsilon^{\mu}_{\rm{HOMO}}$ with the ionization potential $IP = E^{\mu}[N]-E^{\mu}[N-1]$.

The results for linear response TDA singlet excitation energies for optimally tuned, long-range corrected LSDAs and PBE are listed in Tab.~S6 and Tab.~S7 of the SI together with the system-specific, optimal range separation parameter $\omega$. $N_2$ and $F_2$ were not listed due to convergence issues. The tuning procedure is affected by variations of the HEG parametrization, as can be seen by the deviation of the range parameter of the order of 0.01~$\rm{a.u.}^{-1}$. This dependence on the parametrization might be caused by its influence on the HOMO energy, which is equalized during optimally tuning to the $\Delta$SCF ionization energy, which in turn seems to be less affected by the variations of the HEG parametrization. Nevertheless, PIRAs occurred for both LC-LSDA and LC-PBE for the Model 2 parametrization optimized on the ADV data set.\\

A comparison LSDA of (Tab.~S1 in the SI) and LC-LSDA shows the possibility, for example in the case of $\rm{H}_2\rm{O}$, that long-range correction can induce new PIRAs. The opposite case is also possible, for example $\rm{H}_2\rm{CO}$ exhibits a PIRA with PBE, which is suppressed by the optimally-tuned long-range correction. The discussed difference between the long-range correction and its parent functional with respect to PIRAs might be caused by the differences between TDDFT and TDA; the latter was exclusively used for the long-range corrected excitation energies.

\subsection{A Closer Look at Response Anomalies}

The distributions of local differences, induced by variations in the HEG parametrizaton, of the electron density and correlation potential are significantly altered by GGA (Fig.~\ref{PBE_Density_Potential_Error} and~\ref{Cha20_Density_Potential_Error}) and MGGA (Fig.~\ref{r2SCAN_Density_Potential_Error} and~\ref{TPSS_Density_Potential_Error}) enhancements, compared to the LSDA (Fig.~\ref{LDA_Density_Potential_Error}). The diffuse character (especially in the low density regime) of those distributions are amplified by the increase of semi-local dependencies on the correlation energy density enhancement. However, integrated density errors and especially energy differences like the adiabatic ionization potential, electron affinity and the singlet--trip gap (Tabs.~\ref{Adiabatic_LDA},~\ref{Adiabatic_GGA} and~\ref{Adiabatic_MGGA}) for the test system $\rm{SO}_2$ are not affected by variations of the HEG parametrization.\\

Excitation energies evaluated via linear response TDDFT or TDA (Tabs.~S1--S7 in the SI) for our test set of small molecules do show a considerable amount of anomalies, which we termed PIRAs. Those significant deviations from the reference HEG parametrizations (PW92 or Cha16Mod) are exceeding values of 0.1~eV for singlet excitations. PIRAs could be caused either by variations in the correlation potential (respectively by the corresponding molecular orbitals and energies), the correlation kernel or by a combination of both. All three possibilities can be independently tested either by constraining the correlation potential or the kernel to the reference parametrization PW92, whereas all other quantities are varied according to the HEG parametrizations self-consistently. (In some cases for TPSS, convergence could not be obtained due to the lack of variational consistency induced by the interplay of a correlation potential which does not represent the actual functional derivative of the energy functional.) The third possibility could be eliminated simply by simultaneously constraining both the potential and the kernel to the reference parametrization. A less ad hoc procedure would be the elimination of the first-order variation of the energy functional with respect to the HEG parametrization $\delta \tilde{E}_{\rm{C}}[\epsilon_{\rm{C}}^{\rm{HEG}}]=0$ by the following ansatz
\begin{equation}
    \tilde{E}_{\rm{C}} = \int \left[f_{\rm{C}}[\epsilon_{\rm{C}}^{\rm{HEG}}] - \frac{\delta f_{\rm{C}}}{\delta \epsilon_{\rm{C}}^{\rm{HEG}}}\bigg\vert_{\epsilon_{\rm{C}}^{\rm{HEG}}=\epsilon_0}(\epsilon_0-\epsilon_{\rm{ref}})\right]\mathrm{d}\mathbf{r},
    \label{Functional_Linearization}
\end{equation}
evaluated for the test HEG parametrization $\epsilon_0$ and the reference parametrization $\epsilon_{\rm{ref}}$. This construction does effect the energy density, potential and the kernel such that variational consistency is obtained through the evaluation of the self-consistent field and its linear response. This procedure is only applicable to GGAs and MGGAs, because it would always reduce to the reference parametrization in the case of LSDA. \\

Formaldehyde shows PIRAs for all tested functional classes and was therefore selected as a case study for the introduced analysis of the three potential causes. Tab.~\ref{TDDFT_Analysis_LDA} lists singlet excitation energies calculated with LSDA for various HEG parametrizations. The RPAF and the Model 2 ADV parametrization leads to PIRAs, but the influence of the variation of the parametrization seems to be different. In case of RPAF, only a change to the PW92 correlation kernel effectively suppresses the anomaly, whereas only the introduction of the PW92 potential suppresses the anomaly for the Model 2 ADV parametrization. This pattern for Model 2 ADV and RPAF repeats itself for the tested GGAs (Tab.~\ref{TDDFT_Analysis_GGA}) and MGGAs (Tab.~\ref{TDDFT_Analysis_MGGA}). This result suggests that both the curvature of the HEG parametrization and its first derivative can introduce sufficient differences for PIRAs to occure. \\

The application of the elimination of the first variation with respect to the HEG parametrization of the correlation-energy functional, introduced in Eq.~(\ref{Functional_Linearization}), does effectively suppress PIRAs in all cases but one. The only outlier occurs for RPAF applied to the MGGA TPSS. Again, the common pattern for RPAF also applies, that a change to the PW92 correlation kernel suppresses the PIRA. This instance might indicate that, for sufficiently high differences in the parametrizations (which is the case for PW92 and RPAF) also higher-order variations in the correlation-energy functional can lead to PIRAs. Nevertheless, the fact that the elimination of the first variation works both for GGAs with different parametrization references as well as for MGGAs might suggest that most cases of PIRAs are correlated to this property of the correlation energy functional.

\begin{table}[H]
\centering
\scriptsize
\begin{tabular}{llrrrrrrrr}
\hline
 & [eV] &
$\mathrm{Model1}^{\mathrm{SC}}$ &
$\mathrm{Model1}^{\mathrm{ADV}}$ &
$\mathrm{Model2}^{\mathrm{SC}}$ &
$\mathrm{Model2}^{\mathrm{ADV}}$ &
Cha16Mod &
Wu20 &
VWN5 &
RPAF \\
\hline\hline

\multirow{6}{*}{\centering $\mathrm{LDA}$}
                  & $\Delta_{\mathrm{max,0}}$               & 0.040 & 0.037 & 0.015 & \textbf{0.195} & 0.057 & 0.039 & 0.008 & \textbf{0.112}\\
                  & $|\Delta_0|$                            & 0.012 & 0.011 & 0.009 & 0.037 & 0.032 & 0.011 & 0.003 & 0.045 \\
                  & $\Delta_{\mathrm{max,1}}$               & 0.041 & 0.037 & 0.014 & \textbf{0.195} & 0.051 & 0.040 & 0.008 & 0.078 \\
                  & $|\Delta_{\mathrm{1}}|$                 & 0.012 & 0.012 & 0.004 & 0.035 & 0.015 & 0.011 & 0.003 & 0.029 \\
                  & $\Delta_{\mathrm{max,2}}$               & 0.015 & 0.010 & 0.015 & 0.005 & 0.028 & 0.006 & 0.004 & \textbf{0.113} \\
                  & $|\Delta_{\mathrm{2}}|$                 & 0.010 & 0.006 & 0.010 & 0.003 & 0.018 & 0.004 & 0.003 & 0.073 \\
\\
\hline
\end{tabular}

\caption{Linear response TDDFT first singlet excitation energies $\Delta E$, the maximal deviations $\Delta_{\rm{max}}$ between different HEG correlation energy density parametrizations and the mean absolute deviations $|\Delta|$ for the first 10 excitations at the equilibrium geometry of $\mathrm{H}_2\mathrm{CO}$ in eV with respect to PW92. All calculations with index $0$ are performed with LDA/def2-TZVPD, index $1$ refers to calculations with a fixed correlation potential $v_c[\rho_\alpha,\rho_\beta] = v_c^{\rm{PW92}}$ for various correlation kernels and index $2$ refers to calculations with a fixed correlation kernel $f_c[\rho_\alpha,\rho_\beta] = f_c^{\mathrm{PW92}}$ for various correlation potentials. Bold printed numbers highlight errors exceeding 0.1~eV.}
\label{TDDFT_Analysis_LDA}
\end{table}

\begin{table}[H]
\centering
\scriptsize
\begin{tabular}{llrrrrrrrr}
\hline
 & [eV] &
$\mathrm{Model1}^{\mathrm{SC}}$ &
$\mathrm{Model1}^{\mathrm{ADV}}$ &
$\mathrm{Model2}^{\mathrm{SC}}$ &
$\mathrm{Model2}^{\mathrm{ADV}}$ &
Cha16Mod &
Wu20 &
VWN5 &
RPAF \\
\hline\hline

\multirow{8}{*}{\centering $\mathrm{PBE[PW92]}$}
                  & $\Delta_{\mathrm{max,0}}$               & 0.066 & 0.064 & 0.014 & \textbf{0.170} & 0.048 & 0.066 & 0.007 & \textbf{0.112} \\
                  & $|\Delta_0|$                            & 0.015 & 0.010 & 0.010 & 0.036 & 0.028 & 0.010 & 0.003 & 0.053 \\
                  & $\Delta_{\mathrm{max,1}}$               & 0.066 & 0.063 & 0.013 & \textbf{0.165} & 0.047 & 0.067 & 0.007 & 0.025 \\
                  & $|\Delta_{\mathrm{1}}|$                 & 0.010 & 0.009 & 0.002 & 0.032 &  0.008 & 0.010 & 0.001 & 0.009 \\
                  & $\Delta_{\mathrm{max,2}}$               & 0.013 & 0.007 & 0.013 & 0.007 & 0.034 & 0.005 & 0.004 & \textbf{0.110} \\
                  & $|\Delta_{\mathrm{2}}|$                 & 0.009 & 0.004 & 0.009 & 0.004 & 0.021 & 0.003 & 0.003 & 0.057 \\
                  & $\Delta_{\mathrm{max,3}}$               & 0.000 & 0.000 & 0.000 & 0.000 & 0.000 & 0.000 & 0.000 & 0.024 \\
                  & $|\Delta_{\mathrm{3}}|$                 & 0.000 & 0.000 & 0.000 & 0.000 & 0.000 & 0.000 & 0.000 & 0.013 \\
\\

\multirow{8}{*}{\centering $\mathrm{Cha20[Cha16Mod]}$}
                  & $\Delta_{\mathrm{max,0}}$               & \textbf{0.115} & \textbf{0.112} & 0.063 & \textbf{0.272} & 0.050 & \textbf{0.115} & 0.043 & \textbf{0.136} \\
                  & $|\Delta_0|$                            & 0.029 & 0.033 & 0.021 & 0.063 & 0.028 & 0.034 & 0.029 & 0.074 \\
                  & $\Delta_{\mathrm{max,1}}$               & \textbf{0.113} & \textbf{0.111} & 0.061 & \textbf{0.270} & 0.048 & \textbf{0.114} & 0.041 & 0.060 \\
                  & $|\Delta_{\mathrm{1}}|$                 & 0.018 & 0.018 &  0.011 & 0.041 & 0.008 & 0.018 & 0.007 & 0.022 \\
                  & $\Delta_{\mathrm{max,2}}$               & 0.021 & 0.028 & 0.021 & 0.039 & 0.032 & 0.028 & 0.036 & \textbf{0.130} \\
                  & $|\Delta_{\mathrm{2}}|$                 & 0.013 & 0.017 & 0.013 & 0.024 & 0.020 & 0.017 & 0.023 & 0.068 \\
                  & $\Delta_{\mathrm{max,3}}$               & 0.000 & 0.000 & 0.000 & 0.002 & 0.000 & 0.001 & 0.000 & 0.034 \\
                  & $|\Delta_{\mathrm{3}}|$                 & 0.000 & 0.000 & 0.000 & 0.000 & 0.000 & 0.000 & 0.000 & 0.016 \\
\\
\hline
\end{tabular}

\caption{Linear response TDDFT first singlet excitation energies $\Delta E$, the maximal deviations $\Delta_{\rm{max}}$ between different HEG correlation energy density parametrizations and the mean absolute deviations $|\Delta|$ for the first 10 excitations at the equilibrium geometry of $\mathrm{H}_2\mathrm{CO}$ in eV with respect to PW92. All calculations with index $0$ are performed with PBE or Cha20/def2-TZVPD, index $1$ refers to calculations with a fixed correlation potential $v_c[\rho_\alpha,\rho_\beta] = v_c^{\rm{PW92}}$ for various correlation kernels, index $2$ refers to calculations with a fixed correlation kernel $f_c[\rho_\alpha,\rho_\beta] = f_c^{\mathrm{PW92}}$ for various correlation potentials and index $3$ refers to calculations where the firs variation $\delta E_c[\epsilon_c^{\rm{HEG}}]=0$ is eliminated with respect to the reference parametrizations PW92 and Cha16Mod. Bold printed numbers highlight errors exceeding 0.1~eV.}
\label{TDDFT_Analysis_GGA}
\end{table}

\begin{table}[H]
\centering
\scriptsize
\begin{tabular}{llrrrrrrrr}
\hline
 & [eV] &
$\mathrm{Model1}^{\mathrm{SC}}$ &
$\mathrm{Model1}^{\mathrm{ADV}}$ &
$\mathrm{Model2}^{\mathrm{SC}}$ &
$\mathrm{Model2}^{\mathrm{ADV}}$ &
Cha16Mod &
Wu20 &
VWN5 &
RPAF \\
\hline\hline

\multirow{8}{*}{\centering $\mathrm{r2SCAN[PW92]}$}
                  & $\Delta_{\mathrm{max,0}}$               & 0.075 & 0.070 & 0.017 & \textbf{0.244} & 0.048 & 0.074 & 0.009 & \textbf{0.529}\\
                  & $|\Delta_0|$                            & 0.015 & 0.015 & 0.009 & 0.031 & 0.010 & 0.012 & 0.002 & 0.314 \\
                  & $\Delta_{\mathrm{max,1}}$               & 0.068 & 0.068 & 0.010 & \textbf{0.249} & 0.068 & 0.072 & 0.007 & \textbf{0.176} \\
                  & $|\Delta_{\mathrm{1}}|$                 & 0.011 & 0.011 & 0.003 & 0.034 & 0.015 & 0.011 & 0.002 & \textbf{0.106} \\
                  & $\Delta_{\mathrm{max,2}}$               & 0.013 & 0.017 & 0.013 & 0.010 & 0.023 & 0.010 & 0.003 & \textbf{0.755} \\
                  & $|\Delta_{\mathrm{2}}|$                 & 0.010 & 0.010 & 0.010 & 0.006 & 0.013 & 0.006 & 0.002 & 0.433 \\
                  & $\Delta_{\mathrm{max,3}}$               & 0.000 & 0.000 & 0.000 & 0.001 & 0.000 & 0.000 & 0.000 & 0.025 \\
                  & $|\Delta_{\mathrm{3}}|$                 & 0.000 & 0.000 & 0.000 & 0.000 & 0.000 & 0.000 & 0.000 & 0.014 \\
\\

\multirow{8}{*}{\centering $\mathrm{TPSS[PW92]}$}
                  & $\Delta_{\mathrm{max,0}}$               & 0.078 & 0.074 & 0.018 & \textbf{0.265} & 0.060 & 0.077 & 0.008 & \textbf{0.182} \\
                  & $|\Delta_0|$                            & 0.014 & 0.012 & 0.008 & 0.043 & 0.033 & 0.012 & 0.004 & 0.079 \\
                  & $\Delta_{\mathrm{max,1}}$               & 0.076 & 0.072 & 0.016 & \textbf{0.265} & 0.058 & 0.079 & 0.009 & $-$ \\
                  & $|\Delta_{\mathrm{1}}|$                 & 0.012 & 0.011 & 0.003 & 0.039 & 0.010 & 0.012 & 0.002 & $-$ \\
                  & $\Delta_{\mathrm{max,2}}$               & 0.009 & 0.002 & 0.010 & 0.007 & $-$ & 0.006 & 0.005 & 0.098 \\
                  & $|\Delta_{\mathrm{2}}|$                 & 0.006 & 0.004 & 0.006 & 0.005 & $-$ & 0.004 & 0.004 & 0.052 \\
                  & $\Delta_{\mathrm{max,3}}$               & 0.009 & 0.006 & 0.005 & 0.002 & 0.002 & 0.001 & 0.001 & \textbf{0.126} \\
                  & $|\Delta_{\mathrm{3}}|$                 & 0.005 & 0.003 & 0.004 & 0.001 & 0.002 & 0.001 & 0.001 & 0.047 \\
\\
\hline
\end{tabular}

\caption{Linear response TDDFT first singlet excitation energies $\Delta E$, the maximal deviations $\Delta_{\rm{max}}$ between different HEG correlation energy density parametrizations and the mean absolute deviations $|\Delta|$ for the first 10 excitations at the equilibrium geometry of $\mathrm{H}_2\mathrm{CO}$ in eV with respect to PW92. All calculations with index $0$ are performed with r2SCAN or TPSS/def2-TZVPD, index $1$ refers to calculations with a fixed correlation potential $v_c[\rho_\alpha,\rho_\beta] = v_c^{\rm{PW92}}$ for various correlation kernels, index $2$ refers to calculations with a fixed correlation kernel $f_c[\rho_\alpha,\rho_\beta] = f_c^{\mathrm{PW92}}$ for various correlation potentials and index $3$ refers to calculations where the firs variation $\delta E_c[\epsilon_c^{\rm{HEG}}]=0$ is eliminated with respect to the reference parametrization PW92. Bold printed numbers highlight errors exceeding 0.1~eV.}
\label{TDDFT_Analysis_MGGA}
\end{table}

\section{Conclusion}

The analytic parametrization of the spin-polarized correlation energy density of the HEG can be effectively automatized by symbolic regression, effectively as a series of one-dimensional optimization problems. The regression itself was only applied to the unpolarized data set. The applicability of the parametization was subsequently extended to the polarized data by re-optimization of the fitting parameters. The noval interpolation ansatz, trained on the SV data set, in Eq.~(\ref{SymbolicRegression}) exhibits analytic simplicity and can be optimized to high precision. Nevertheless, the correct asympotics of the high-and low-density limits in first order are not automatically rediscovered. A subsequent asymptotic refinement of the interpolation ansatz leads to two modified model expressions, Eqs.~(\ref{model1}) and ~(\ref{model2}).\\

Both models can be optimized with high numerical precision on an all three tested QMC data sets, thereby demonstrating their universal applicability. The complexity of the two model expressions (measured by the number of nodes in the respective expression trees~\cite{RN2025}) are comparable and in many cases much simpler than currently used parametrizations, while providing outstanding accuracy with only two (for Model 1) or eight (for Model 2) fitting parameters, including the full spin-interpolation. The direct spin interpolation of Model 1 does only necessitate the optimization for the para- and ferromagnetic data sets, whereas Model 2 uses a highly accurate spin interpolation scheme, optimized on spin polarized data. The comparison in Tab.~\ref{RMS_Parametrizations} between VWN5 and PW92 with the new models clearly shows that the numerical accuracy is comparable or even higher than the currently used parametrizations. However, the actual physical relevance of that precision is irrelevant as long as the mutual deviations between QMC and RPA data sets are orders of magnitude higher than their internal statistical errors (see the discussion in Ref.~\citenum{RN2025} for more details).  \\

The highly accurate analytical interpolation of different QMC data sets enables the numerical investigation of their impact on self-consistent-field solutions and their linear response for molecular systems in detail. Local differences in the electron density and correlation potential were demonstrated to be critical for linear response excitation energy values with anomalies occurring for (LC)LSDA, (LC)GGAs and MGGAs of the order of 0.1~eV. Those numerical artifacts are caused in almost all cases solely by the first variation of the correlation energy with respect to its dependence on the HEG parametrization. \\

This finding indicates that the numerical and analytical precision for the HEG energy density can be essential for the reproducibility of TDDFT results, especially in the context of non-empirical exchange--correlation functionals. Further investigations could benchmark the error propagation induced by variations of the HEG to clarify its importance for extended systems. Furthermore, our model interpolations fail to interpolate the RPAF data set, which shows large deviations with respect to the investigated QMC data sets. A universal interpolation scheme with higher-order asymptotics is currently investigated in our research group.

\section*{Acknowledgments}

We would like to thank Saverio Moroni for the discussion of the method-depended QMC uncertainties. GPT-6 Astra~\cite{OpenAI_GPT6Astra} (OpenAI) was used for the revision of the python scripts.

\section*{Conflicts of Interest}

The authors declare no conflict of interest.

\section*{Supportive Information}

All python-scripts for the reproduction of the parametrizations and electronic structure calculations are appended as well as tables~S1-S7 with the linear-response excitation energies for various small molecules. 

\section*{Data Availability}

The data supporting the findings of these study were generated by numerical simulations. The Jupyter notebooks used to generate the simulations are provided as Supplementary Material.

\bibliography{literature.bib}

\end{document}